\documentclass[acmsmall,nonacm]{acmart}

\usepackage[utf8]{inputenc}

\title{Sampling from an Unknown Uniform Generator} 

\author{Romaric Duvignau}
\email{duvignau@chalmers.se}
\affiliation{%
  \institution{Department of Computer Science and Engineering,
Chalmers University of Technology and University of Gothenburg}
  \city{Gothenburg}
  \country{Sweden}
}
\date{}

\usepackage{algorithm}
\usepackage{algpseudocode}
\usepackage{amsmath,amsfonts,mathrsfs,amsthm}
\usepackage{alltt}
\usepackage{verbatim}
\usepackage{multicol}

\usepackage{graphicx}
\usepackage{float}
\usepackage{pgf, tikz, calc}
\usepackage{tikz-3dplot}
\usetikzlibrary{shapes,arrows,positioning,snakes,patterns,decorations.pathreplacing,arrows.meta}

\usepackage{color}
\usepackage{colortbl}
\usepackage{url}
\usepackage{array}
\usepackage{textcomp}

\usepackage{hyperref}
\hypersetup{pdftex,
  colorlinks=false,
  pdfborder={0 0 0}}
\usepackage{hypcap}

\usepackage{dsfont}
\usepackage{xfrac}
\usepackage{stmaryrd}
\usepackage{mathtools}

\tikzstyle{vert}=[draw,circle,minimum size=6pt,inner sep=1pt]
\tikzstyle{vertex}=[circle, draw, thin, minimum size=17pt, inner sep=0pt]
\tikzstyle{v}=[draw,circle,fill=black,minimum size=6pt,inner sep=0pt]
\tikzstyle{deleted}=[dotted,thin,gray]

\renewcommand{\arraystretch}{1.5}

\newtheorem{theorem}{Theorem}
\newtheorem{lemma}[theorem]{Lemma}
\newtheorem{definition}{Definition}
\newtheorem{proposition}[theorem]{Proposition}
\newtheorem{corollary}[theorem]{Corollary}

\newtheorem*{characterization-restatement}{Theorem~\ref*{simulation_theorem_intro}}
\makeatletter
\newcommand{\labelrestatement}[2]{%
  \phantomsection
  \edef\@currentlabel{\getrefnumber{#1}}%
  \label{#2}}
\makeatother

\newenvironment{remark}[1][Remark]{\begin{trivlist}
\item[\hskip \labelsep {\bfseries #1}]}{\end{trivlist}}
\newenvironment{notation}[1][Notation]{\begin{trivlist}
\item[\hskip \labelsep {\bfseries #1}]}{\end{trivlist}}

\newcommand{\oeis}[1]{\href{https://oeis.org/#1}{\textsc{Oeis/#1}}}

\newcommand{\bigo}{\mathcal{O}}
\newcommand{\pr}{\mathbb{P}}

\newcommand{\supp}{\hbox{Supp}}

\DeclareRobustCommand{\stirling}{\genfrac\{\}{0pt}{}}
\newcommand{\st}{\;|\;}

\newcommand{\ie}{\textit{i.e.}}
\newcommand{\eg}{e.g.}

\newcommand{\inter}[2]{\llbracket #1, #2 \rrbracket}
\newcommand{\intn}[1]{\llbracket #1 \rrbracket}

\newcommand{\draw}{\texttt{UniformSampler($V$)}}
\newcommand{\uniform}{\texttt{UniformSampler($V$)}}
\newcommand{\rv}{\texttt{UniformSampler($V$)}}
\newcommand{\rva}{\texttt{UniformSampler}}

\newcommand{\bernoulli}[1]{\hbox{\textbf{Ber}}(#1)}
\newcommand{\bin}[2]{\hbox{\textbf{Bin}}(#1, #2)}

\newcommand{\unif}[1]{\hbox{\textbf{Uniform}}(#1)}
\newcommand{\poisson}[1]{\hbox{\textbf{Poisson}}(#1)}

\newcommand{\inlinefigure}[3]{%
  \begingroup
  \renewcommand{\sfdefault}{lmss}%
  \renewcommand{\ttdefault}{lmtt}%
  \renewcommand{\small}{\fontsize{9}{11}\selectfont}%
  \renewcommand{\footnotesize}{\fontsize{8}{9.5}\selectfont}%
  \renewcommand{\scriptsize}{\fontsize{7}{8}\selectfont}%
  \renewcommand{\Large}{\fontsize{14.4}{18}\selectfont}%
  \setlength{\fboxsep}{#2}%
  \setlength{\fboxrule}{0pt}%
  \resizebox{#1}{!}{\fbox{#3}}%
  \endgroup
}

\begin{document}

\begin{abstract} 
We study the fundamental problem of sampling from a target distribution using uniform draws on a finite but unknown set $V$ of size $n$ and independent fair bits. For families with uniformly computable point masses, we show that exact simulation is possible if and only if a size at which an outcome has positive probability yields a computable inverse-polynomial lower bound for that outcome at all larger sizes. We prove sufficiency by constructing a sampler that works for arbitrary countable supports. Beyond the general theory, we present efficient combinatorial algorithms that require only a few uniform samples to generate common distributions such as Bernoulli and Binomial. In particular, we show that despite exact sampling from a binomial distribution with $n$ trials being impossible for any fixed success probability $0<p<1$, for fixed $k$, we can sample a subset of $V$ with independent inclusion probability $k/n$ using at most $(e^2+3)k/2-1+\mathcal{O}(1/n)$ uniform draws in expectation. Our novel and practical sampling methods, along with our analysis, not only provide fundamental insights but also have direct implications for decentralized systems that implement uniform peer-sampling services, where the network size is inherently unknown. 
\end{abstract}


\maketitle

\section{Introduction}

Probabilistic algorithms and randomized Turing machines have been extensively studied since the late 1970s~\cite{rabin1976probabilistic,solovay1977fast,gill1977computational,karp1980connections}, raising foundational questions about simulation and computability with randomness.  
%
%
In the classical model of exact sampling, an algorithm has access to independent unbiased random bits and must output a value with precisely the desired distribution, terminating with probability one. A distribution on the natural numbers can be sampled in this model if and only if its point probabilities are uniformly computable~\cite{grzegorczyk1957definitions}.
Motivated by challenges in distributed systems, we study an extension in which the target distribution depends on the size of an unknown finite set $V$. The algorithm can draw independent uniform elements from $V$, but neither the set nor its size is known to it. We call the resulting task the \textit{unknown simulation} problem: the algorithm must sample exactly from the appropriate distribution despite not knowing $|V|$.
This work thus lays a novel foundation for (efficiently) simulating broader classes of probability distributions within the Turing framework whenever access to the randomness set is concealed. 

\subsection{Motivating Example}\label{subsec:motivating-example}

Let us illustrate the unknown simulation problem studied here with a concrete example coming from distributed systems~\cite{tanenbaum2017distributed}. In a peer-to-peer overlay, a peer can use its \emph{partial view}, i.e., a set of $k$ neighbors, to choose where to forward messages. When a new peer $u$ joins a network with peer set $V$, some of the existing peers may need to replace a neighbor with $u$ in their partial views so that their views stay uniform over the enlarged network. Typically, the joining peer can access a \textit{peer-sampling service} that ideally returns a uniformly random identifier from the $n=|V|$ existing peers on each independent call. For large networks, it is not scalable to have all peers maintaining accurate membership lists or the exact value of $n$. 
For simplicity, let's assume no other peer joins or leaves during an update.
After the join, each existing peer has $n$ eligible neighbors, excluding itself. The new peer $u$ should therefore be included in each view with probability $k/n$, independently across views. It needs the selected identifiers to send the replacement requests.
To preserve independent uniform views, we only need to sample a $k/n$ binomial subset of $V$ independently of the current views. Each selected peer then independently chooses one of its neighbors uniformly at random and replaces it with $u$.
In this work, we provide such a sampling mechanism and prove that, for fixed $k$ as $n$ grows, it uses fewer than $5.2k-1+\mathcal{O}(1/n)$ calls to the peer sampler in expectation, without knowing $n \geq k+1$. 
We describe the problem in more detail in Section~\ref{subsec:subsets} and show how to select the recipients and update their views.
This real-world example motivated us to investigate which families of probability distributions can be simulated when sampling from an opaque set.

\subsection{Contributions} \label{subsec:contrib} 

We exactly characterize which families can be simulated in the \textit{opaque-set model}, where the algorithm can store sampled labels and use them only through equality comparisons. We give efficient algorithms for common distributions, including binomial subsets. For binomial counts we also consider the \textit{integer-drawing model}, where the algorithm sees the sampled integers and can use the fact that $V=\{1,\ldots,n\}$ for some unknown $n$.

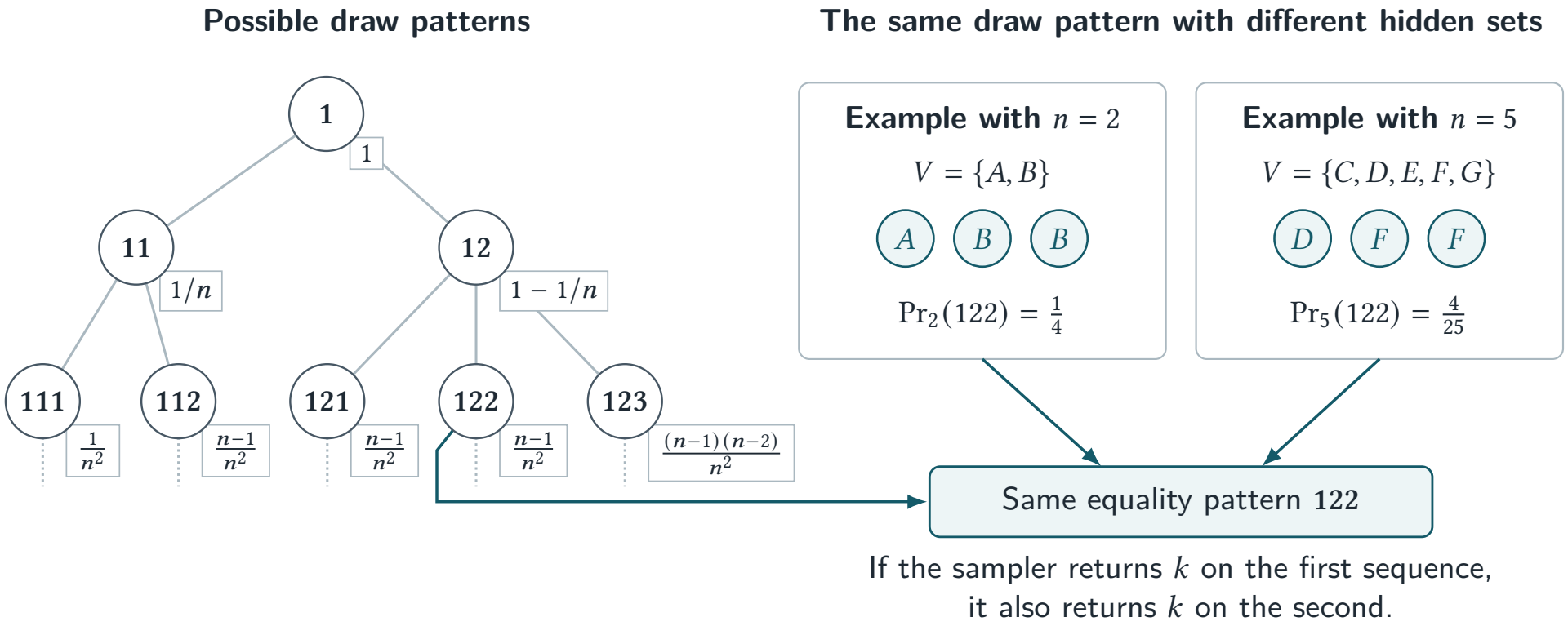
\begin{figure}[tbp]
  \centering
  \inlinefigure{0.95\linewidth}{4pt}{%
\definecolor{ink}{HTML}{1E2933}
\definecolor{muted}{HTML}{475764}
\definecolor{accent}{HTML}{145A69}
\definecolor{wash}{HTML}{EDF5F6}
\definecolor{rule}{HTML}{AAB8C0}

\begin{tikzpicture}[
    font=\sffamily\small,
    text=ink,
    pattern/.style={circle, draw=muted, fill=white, line width=.55pt,
                    minimum size=21pt, inner sep=0pt},
    probability/.style={draw=rule, fill=white, inner xsep=2.8pt,
                        inner ysep=2pt, font=\sffamily\footnotesize},
    panel/.style={draw=rule, rounded corners=3pt, line width=.5pt},
    token/.style={circle, draw=accent, fill=wash, text=accent,
                  line width=.6pt, minimum size=16pt, inner sep=0pt},
    branch/.style={draw=rule, line width=.7pt},
    flow/.style={-{Latex[length=2mm]}, draw=accent, line width=.8pt}
]
  \node[font=\sffamily\small\bfseries] at (3.55,0) {Possible draw patterns};
  \node[font=\sffamily\small\bfseries] at (11.65,0) {The same draw pattern with different hidden sets};

  \foreach \name/\x/\y in {
    1/3.15/-.90,
    11/1.26/-2.23,
    12/4.64/-2.23,
    111/.33/-3.76,
    112/1.68/-3.76,
    121/3.16/-3.76,
    122/4.64/-3.76,
    123/6.12/-3.76}
    \coordinate (p\name) at (\x,\y);

  \foreach \parent/\child in {1/11,1/12,11/111,11/112,12/121,12/122,12/123}
    \draw[branch] (p\parent) -- (p\child);
  \foreach \child in {111,112,121,122,123}
    \draw[branch,densely dotted] (p\child) -- ++(0,-.85);
  \draw[flow] (p122) -- (4.25,-4.25) -- (4.25,-4.76) -- (9.13,-4.76);

  \foreach \name/\mass in {
    1/{1},11/{1/n},12/{1-1/n},111/{\frac1{n^2}},
    112/{\frac{n-1}{n^2}},121/{\frac{n-1}{n^2}},
    122/{\frac{n-1}{n^2}},123/{\frac{(n-1)(n-2)}{n^2}}}
    \node[probability,anchor=north west] at ([xshift=6.5pt,yshift=-6.5pt]p\name)
      {\(\mass\)};
  \foreach \name in {1,11,12,111,112,121,122,123}
    \node[pattern] at (p\name) {\(\boldsymbol{\name}\)};

  \draw[panel] (7.85,-.59) rectangle (11.5,-3.34);
  \draw[panel] (11.8,-.59) rectangle (15.45,-3.34);
  \node[font=\sffamily\small\bfseries] at (9.675,-.96) {Example with \(n=2\)};
  \node[font=\sffamily\small\bfseries] at (13.625,-.96) {Example with \(n=5\)};
  \node at (9.675,-1.50) {\(V=\{A,B\}\)};
  \node at (13.625,-1.50) {\(V=\{C,D,E,F,G\}\)};
  \foreach \x/\letter in {8.91/A,9.675/B,10.44/B,12.86/D,13.625/F,14.39/F}
    \node[token] at (\x,-2.14) {\(\letter\)};
  \node at (9.675,-2.90) {\(\Pr_2(122)=\tfrac14\)};
  \node at (13.625,-2.90) {\(\Pr_5(122)=\tfrac4{25}\)};
  \draw[flow] (9.675,-3.34) -- (10.86,-4.41);
  \draw[flow] (13.625,-3.34) -- (12.45,-4.41);
  \node[draw=accent,fill=wash,rounded corners=3pt,line width=.65pt,
        minimum width=5.0cm,minimum height=.7cm] at (11.65,-4.76)
    {Same equality pattern \(\boldsymbol{122}\)};
  \node[align=center] at (11.65,-5.60)
    {If the sampler returns \(k\) on the first sequence,\\
     it also returns \(k\) on the second.};

\end{tikzpicture}%
}
  \vspace{-0.2cm}
  \caption{Draw patterns for an opaque set of size $n$. The rectangles give
    the probabilities of the full patterns. At depth $m$, the Stirling number
    $\stirling{m}{r}$ counts patterns with $r\le n$ distinct labels.
    Summing over $r$ gives the totals in
    \href{https://oeis.org/A102661}{OEIS A102661} \cite{oeis}; for $n\ge m$, these are the    Bell numbers (\href{https://oeis.org/A000110}{OEIS A000110}).}
  \label{fig:draw-pattern-tree}
\end{figure}

\subsubsection{Characterization of Simulable Distributions}

Let us introduce one of our core results here in a slightly informal but more intuitive version (see Section~\ref{subsec:main_theorem} for the more formal statement):

\begin{theorem}\label{simulation_theorem_intro}
The family $(\rho_n)$, with uniformly computable point masses, is exactly simulable from uniform opaque draws over $V$, $|V|=n$, and independent fair bits if and only if,
whenever $\rho_w(k)>0$, one can compute an exponent $B(w,k)\geq 0$
such that
\[
  \rho_n(k)\geq n^{-B(w,k)}
  \qquad\text{for all } n\geq\max\{2,w\}.
\]
(The computation does not need to terminate when $\rho_w(k)=0$.)
\end{theorem}

In particular, an outcome that can occur at a given size remains possible at every larger size, with probability bounded below by an inverse polynomial in $n$.

We write $\bin{n}{p}$ for the binomial distribution with $n$ trials and success probability $p$.
This sharp characterization rules out many commonly used distributions such as $\bin{n}{1/2}$,
while still allowing other familiar ones, such as $\bin{n}{k/n}$ for a fixed integer $k$ with $1\leq k\leq n$, probably one of the most interesting distributions to simulate in this context, corresponding to the target in-degree of the joining node in our peer-to-peer motivating example. 

\paragraph*{Proof sketch of the characterization}
Our characterization rests on a straightforward observation: a sampler that can
produce an outcome at one set size must retain a non-negligible chance of
producing it at every larger size. Suppose that a sampler returns $k$ at
size $w$. Some finite transcript at that size leads to $k$, and the same
equality pattern remains possible at every larger size $n$. If the
transcript uses $d$ draws and $b$ fair bits, one assignment of labels to
that pattern has probability $n^{-d}2^{-b}$. The witness size $w$ tells
us where to search for such a transcript and thereby obtain an exponent
for the inverse-polynomial lower bound. This rules out distributions
whose probabilities decrease too quickly
(Theorem~\ref{unsimulability_theorem}).
Figure~\ref{fig:draw-pattern-tree} illustrates this on the first three draws.

The converse is constructive. For laws whose finite supports can be
listed effectively, we use the exponent bounds to design a two-step
sampling routine (\S~\ref{subsec:simulable}). The routine draws until a
stopping rule selects an observed number $m \leq n$ of distinct elements,
then samples from a corrected law that accounts for the possibility of
having stopped at a smaller size. To handle arbitrary countable supports,
we discover witnesses through bounded searches and invoke the finite
routine at successive stages. Each stage allocates part of the remaining
probability mass of the outcomes discovered so far; together, these
allocations recover the target law
(Theorem~\ref{infinite_supports_theorem}).


\subsubsection{Efficient Simulation Algorithms}

\begin{table}[t]
\centering
\resizebox{\textwidth}{!}{%
\setlength{\tabcolsep}{5pt}%
\begin{tabular}{|l|l|c|l|}
\hline
\rowcolor[RGB]{230,238,242}
\textbf{Output} & \textbf{Conditions} & \textbf{Expected oracle draws} & \textbf{Proof} \\
\hline
\rowcolor[RGB]{238,244,246}
\multicolumn{4}{|l|}{\textbf{Opaque-set model} (oracle draws from $V$, $n = |V|$)} \\
\hline
Uniform element of $V\setminus W$ & $|W|=k<n$ & $n/(n-k)$ & \S\ref{subsec:subsets} \\
Uniform $k$-subset of $V$ & $1\leq k\leq n$ & $k+\mathcal{O}(1/n)$ & \S\ref{subsec:subsets} \\
Uniform integer in $\{1,\ldots,n\}$ & $n\geq 1$ & $n+1$ & \S\ref{subsec:opt_uniforms} \\
Bernoulli$(k/n)$ & $1\leq k\leq n$ & $k+1+\mathcal{O}(1/n)$ & \S\ref{subsec:bernoulli} \\
$1/n$ binomial subset of $V$ or its count & $n\geq 1$ & $<(e^2-1)/2<3.2$
  & Props.~\ref{cost_premier_doublon}, \ref{prop:sim-duplicate-subset} \\
$k/n$ binomial subset of $V$ or its count & $2\leq k\leq n$ & $\leq (e^2+3)k/2-1+\mathcal{O}(1/n)$
  & Prop.~\ref{prop:improved-bink} \\
\hline
\rowcolor[RGB]{238,244,246}
\multicolumn{4}{|l|}{\textbf{Integer-drawing model} (oracle draws from $\{1,\ldots,n\}$)} \\
\hline
$\bin{n}{1/n}$ count & $n\geq 1$ & $1$ & Prop.~\ref{proposition_bin1} \\
$\bin{n}{k/n}$ count & $2\leq k\leq n$ & $1+\mathcal{O}(1/n)$ & \S\ref{subsubsec:bin-k} \\
\hline
\end{tabular}%
}
\caption{Oracle draw costs. Local random bits are excluded. Asymptotic entries hold as $n$ grows with $k$ fixed.}
\label{tab:summary_results}
\end{table}

In the second part of this work, we explore how to efficiently simulate common and interesting probability distributions from an unknown uniform-sampler without access to the size of the hidden set, cf. Table~\ref{tab:summary_results} for a summary of our results. 
Indeed, the generic algorithmic scheme we present in Section~\ref{sec:chracterization} is rather inefficient in usage of the uniform-sampler. Instead, we design tailored algorithms for uniform and binomial subsets, uniform integers, and Bernoulli and geometric laws. The bounds count oracle draws. For the opaque-set model, they also convert to proportional time bounds in expectation assuming expected constant-time membership tests and amortized expected constant-time insertions for observed labels (relying on e.g. a standard hash-table implementation assuming hashable labels) and constant cost for sampling small random integers. Among the opaque-set algorithms in Table~\ref{tab:summary_results}, all local randomness is used within \textsc{Sim-Duplicate-Subset}.
Most rely on (variants) of known classic sampling procedures~\cite{devroye2006nonuniform}. However, the binomially distributed random samples rely on clever and rather more involved combinatorial constructions which we highlight in the theorem below.

\begin{theorem}
Fix a known integer $k$ with $1\leq k\leq n$. In the opaque-set model, the following algorithms return a $k/n$ binomial subset of $V$:
\begin{itemize}
\item For $k=1$, \textsc{Sim-Duplicate-Subset} uses fewer than $(e^2-1)/2<3.2$ oracle draws in expectation for every $n$ (Propositions~\ref{prop:sim-duplicate-subset} and~\ref{cost_premier_doublon}).
\item For $k\geq 2$, \textsc{Improved-Bink} uses at most $(e^2+3)k/2-1+\mathcal{O}(1/n)$ oracle draws in expectation for fixed $k$ as $n\to\infty$ (Proposition~\ref{prop:improved-bink}).
\end{itemize}
In the integer-drawing model, \textsc{Bin1} returns a $\bin{n}{1/n}$ count with one oracle draw, and \textsc{Bin-k} returns a $\bin{n}{k/n}$ count for $k\geq 2$ with $1+\mathcal{O}(1/n)$ expected oracle draws for fixed $k$ (Algorithm~\ref{algo:bin-k}). The draw counts exclude local random bits.
\end{theorem}

One may observe that for fixed $k$ and large $n$, a $\poisson{k}$ draw can suffice when the task only calls for an approximate count. However, tasks like the one described in Section~\ref{subsec:subsets} call for exact sampling and also need the actual recipients, with each existing peer included independently with probability $k/n$. \textsc{Improved-Bink} produces that subset with a constant expected number of oracle draws as $n$ grows for fixed $k \geq 2$, and without knowing $n$.

\paragraph*{Proof sketch of the binomial subset sampler}
A central ingredient of our approach is the \emph{first-duplicate
algorithm} (Algorithm~\ref{algo_premier_doublon}), a new procedure for
simulating $\bin{n}{1/n}$ from uniform draws over an unknown set $V$ of
size $n$. The algorithm draws until the first repeat, at draw $T$, and
constructs a uniform permutation of the $M=T-1$ distinct labels seen
before that draw. Remarkably, its fixed points form a $1/n$ binomial
subset of $V$: each label is included independently with probability
$1/n$.

To see why, fix $r$ labels and condition on $M=m\geq r$. The probability
that all $r$ labels appear among the $m$ distinct draws, multiplied by
the probability that the permutation fixes them, simplifies to
$(n-r)!/n!$, independently of $m$. Since the first $r$ draws are distinct
with probability $n!/(n^r(n-r)!)$, the joint probability that all $r$
labels are fixed is $n^{-r}$, as required
(Theorem~\ref{theorem:algo2}). This construction already improves on
direct simulation, but finding the first repeat still requires
approximately $\sqrt{\pi n/2}$ draws in expectation.

A technical feat is to reduce this cost, inherent in the
``inverse birthday paradox'' approach, from order $\sqrt{n}$ to
$\mathcal{O}(1)$ expected draws. Our improved algorithm
(Algorithm~\ref{algo_doublonbinn1n}) relies on the generation tree of
Duchon and Duvignau~\cite{duchon2014new}, which recursively builds a
uniform permutation of size $m+1$ from one of size $m$. This tree has the
remarkable property that, along a random descent, the number of fixed
points soon becomes determined for all further descendants.

We couple this descent with the duplicate-search process, extending the
current permutation as new labels arrive. The algorithm can stop as soon
as the fixed-point count is determined, without waiting to learn $M$;
if a repeat occurs first, it stops at the corresponding permutation
size. Synchronizing the tree with the birthday process preserves the
exact distribution while keeping the expected number of draws bounded.
By symmetry, conditional on the resulting count being $j$, the first
$j$ distinct labels form a uniform $j$-subset of $V$. Finally, we combine
such subsets sampled from restricted sets to obtain a $k/n$ binomial
subset, with an expected draw bound whose leading term is linear in fixed
$k$ as $n$ grows.

\subsection{Related Work} \label{subsec:related_work}

\paragraph{Random bit extractors}

The fundamental problem in the domain of randomness extraction is the design of so-called ``bit extractors.''  
In a famous three-page note~\cite{von_neumann_extractor,von1963various}, von Neumann introduced in 1951 a now well-known and extensively studied technique, commonly referred to as the ``von Neumann extractor,'' for simulating a fair coin using a biased one.  
Given a sequence of independent and identically distributed (i.i.d.) biased random bits, von Neumann's extractor produces a stream of independent unbiased bits simply by sampling two bits $b_1$ and $b_2$ and returning $b_1$ if they happen to be different, and otherwise retrying with the next two samples.
Its correctness relies on both events having the same probability $p (1-p)$ when sampling $p$-biased bits.

An early seminal contribution by Knuth and Yao~\cite{knuth1976complexity} introduced complexity-theoretic analysis of simulation algorithms in terms of the number of random bits required for exact nonuniform random variate generation.  
One of their core results is a generic method based on the binary expansion of probability distributions, which guarantees the use of at most $2 + E$ random bits in expectation, where $E$ is the binary entropy of the target distribution.  
In a notorious short handwritten note in 1990, Dijkstra~\cite{dijkstra1990making} extends von Neumann's method by making a fair roulette from a possibly biased coin, going beyond simply random bit generation to simulation of probability distributions from a bit stream of unknown bias.

Since then, numerous works have extended these simulation methods, leading to the development of deterministic extractors, seeded extractors, and multiple-source extractors (see, among others,~\cite{pae2006randomizing,barak2006extracting}, as well as the brief survey~\cite{shaltiel2011introduction} and references therein).  
In~\cite{peres1992iterating}, Peres demonstrated that iterating von Neumann's extractor allows the number of unbiased bits produced to approach the entropy bound arbitrarily closely.  
In an information-theoretic setting, Vembu and Verdú~\cite{vembu1995generating} investigated how efficiently fair bits can be extracted from a biased source when allowing slight deviations from ideal randomness.  
Notably,~\cite{juels2000how} introduced an optimal algorithm for converting a biased die into a fair coin, maximizing the number of coin flips that can be extracted from a single die roll. 
More recently,~\cite{dodis2020extracting} advanced the well-studied problem of extracting nearly uniform randomness from an arbitrary source with sufficient min-entropy.  
In~\cite{lei2023efficient}, an efficient algorithm was proposed for generating a discrete uniform distribution over a set of $p$ elements using a biased random source, when $p$ is prime, generalizing von Neumann’s method~\cite{von_neumann_extractor} and improving upon the computational efficiency of Dijkstra’s roulette algorithm~\cite{dijkstra1990making}. %

A \textit{Bernoulli factory} generates a bit with success probability $f(p)$ from independent bits of unknown bias $p$, for a given function $f$~\cite{keane1994bernoulli,nacu2003fast,latuszynski2011simulating}. If the target is $\rho_n=\bernoulli{f(1/n)}$, a factory that works at the biases $p=1/n$ gives an opaque-set sampler. Each equality test on a fresh pair of oracle draws supplies an independent input bit of bias $1/n$. Factories can also be supplied with bits of bias $2^{-n}$, whose exact simulation from the opaque-set oracle is ruled out by Theorem~\ref{simulation_theorem_intro}. In our model, target distributions can have countable support. Even for a bit-valued target, testing whether three draws are all distinct gives a law that a factory fed only the collision bits cannot reproduce over the full range $n\geq 2$ (Section~\ref{subsec:bernoulli}).

Alternatively, as we demonstrate concerning the simulability of the target distribution, the uniform source may be equivalently taken directly over integers ranging from $1$ to $n$. We also observe, however, that the problem is somewhat simpler in this setting entailing simpler and more efficient simulation algorithms.
To the best of our knowledge, we are the first to introduce results on randomness extraction from a uniform source over a concealed set of elements.  

\paragraph{Peer sampling in distributed systems}
Our work explores the capabilities of idealized decentralized peer samplers from the perspective of building probabilistic sampling algorithms.
Peer-to-peer (P2P) networks form the backbone of decentralized systems, enabling applications ranging from content distribution and overlay networks to modern blockchain infrastructures. At the core of many P2P protocols lies \textit{peer sampling}: the ability to retrieve a randomly selected participant from the network.
As noted by Van Steen and Tanenbaum~\cite{tanenbaum2017distributed}, a simple yet impractical approach is to use a centralized service that tracks all nodes. While feasible for small networks, such an approach does not scale. Consequently, research has instead focused on designing efficient decentralized peer samplers.  

A widely adopted technique~\cite{jelasity2007gossip} for peer sampling employs \emph{epidemic protocols}, which rely on periodic exchanges of neighborhood information between randomly selected peers. Each peer maintains a \emph{partial view}, i.e., a list of $k$ neighbors, ideally selected uniformly at random from the entire network. Nodes update their views by periodically exchanging portions of their partial views with others. As long as peer selection from these views occurs as frequently as their views get refreshed, the service provides statistically unbiased samples~\cite{tanenbaum2017distributed}. 
Alternative methods, such as random walks~\cite{massoulie2006peer}, trade off uniformity for reduced state maintenance but introduce biases toward high-degree nodes~\cite{guerraoui2024peerswap}.  

Using peer samplers as building blocks for consensus was surveyed by Becchetti, Clementi, and Natale~\cite{becchetti2020consensus}, who describe the simplest non-trivial method as \emph{voter dynamics}: at each round, every node copies the state of a neighbor sampled uniformly at random.  
Despite its simplicity, this process reaches consensus with high probability within $\mathcal{O}(n^3 \log n)$ rounds, while using the median from one's own state and those of two randomly chosen neighbors, this drops to $\mathcal{O}(\log n)$ rounds. 
In practice, peer sampling plays a critical role in leaderless consensus protocols like Avalanche~\cite{wang2023sok}, where randomness ensures probabilistic agreement. However, recent work~\cite{amores2024analysis} has exposed vulnerabilities in these protocols, underscoring the need for more rigorous theoretical analysis of peer sampling mechanisms and their theoretical capabilities.   

Specifically, the randomness guarantees of peer samplers have recently been investigated in~\cite{guerraoui2024peerswap}, with execution time bounds established for \textsc{PeerSwap}, a novel scalable peer-sampling service. The authors also highlight the need for further theoretical analysis, in particular concerning randomness guarantees. In our model, we assume an idealized peer sampler that returns an independent uniform peer on each call, with the network size $n$ unknown to the algorithm.

\paragraph{Random extractors from peer samplers}

Our practical sampling algorithms relate to research efforts that build estimators on top of peer samplers. A typical example is the estimation of a P2P network's size, as surveyed in~\cite{le2006peer}. The authors present three distinct approaches: the first relies on random walks and the \textit{inverted birthday paradox}~\cite{bawa2003estimating}, the second employs probabilistic polling, and the third utilizes epidemic-based information aggregation.  

The \textit{birthday paradox}~\cite{flajolet1992birthday}, while not a paradox in a strict sense, refers to the counterintuitive probability that two people in a room share the same birthday. Surprisingly (for some), this probability exceeds 50\% with just 23 individuals. The inverted birthday paradox method leverages this principle to infer the total population size: by sampling peers (in lieu of birthdays) uniformly at random in a given network until a duplicate is found, one can estimate the network size as approximately $N^2/2$, where $N$ is the number of samples taken before encountering a duplicate.  
The \textit{Sample\&Collide} method introduced in~\cite{massoulie2006peer} refines this idea, striking a balance between accuracy and computational cost.  

In our work, we similarly exploit the birthday paradox, as some of our algorithms produce results upon encountering the first duplicate sample. This marks the earliest point at which a simulation algorithm—relying solely on randomly sampled peer identifiers—can actually infer some information about the network size, other than a simple lower bound, when one has no clue about the order of magnitude of such said size.  
The key innovation in our most advanced sampling methods lies in surpassing the $\Omega(\sqrt{n})$ sample requirement of traditional birthday-paradox-based techniques, which must collect nodes until the first duplicate before making a decision.  
Section~\ref{subsec:subsets} uses the resulting binomial subset sampler to select the recipients of a join update under an ideal uniform peer oracle.

\begin{table}[tbp]
\centering
\caption{Roadmap of the paper.}
\label{tab:roadmap}
\begingroup
\small
\setlength{\tabcolsep}{0pt}
\renewcommand{\arraystretch}{1.1}
\newcommand{\roadmaplink}[2]{\hyperref[#1]{\ref*{#1}~#2}}
\newcommand{\roadmapsection}[1]{\parbox[c]{0.21\linewidth}{\raggedright\textbf{#1}}}
\newenvironment{roadmapentries}{%
  \begin{minipage}[c]{\dimexpr0.79\linewidth-6pt\relax}%
  \begin{tabular}{@{}>{\raggedright\arraybackslash}p{0.39\linewidth}@{\hspace{6pt}}%
    >{\raggedright\arraybackslash}p{\dimexpr0.61\linewidth-6pt\relax}@{}}%
}{\end{tabular}\end{minipage}}
\begin{tabular}{@{}l@{\hspace{6pt}}l@{}}
\hline
\roadmapsection{Section}
& \begin{roadmapentries}
  \textbf{Subsection} & \textbf{What to find}
  \end{roadmapentries} \\
\hline
\roadmapsection{\roadmaplink{sec:unknown}{Unknown Simulation}}
& \begin{roadmapentries}
  \roadmaplink{subsec:prelim}{Preliminaries}
  & Notation and definitions for probability distributions and simulation. \\
  \roadmaplink{subsec:main_theorem}{Characterization Theorem}
  & A necessary and sufficient condition for exact simulation, including countable supports. \\
  \roadmaplink{subsec:sampling_model}{Sampling Model}
  & Uniform draws from an unknown set and the information revealed by their equality patterns. \\
  \roadmaplink{subsec:local_alea}{Local Randomness}
  & Fair bits, support restrictions, and the relationship to draw-only simulation.
  \end{roadmapentries} \\
\hline
\roadmapsection{\roadmaplink{sec:chracterization}{Characterization of Simulable Distributions}}
& \begin{roadmapentries}
  \roadmaplink{subsec:unsimulability}{Non-Simulability}
  & The necessary probability lower bound and its computable witness. \\
  \roadmaplink{subsec:simulable}{Finite Sampling Routine}
  & A constructive simulation scheme for effectively listed finite supports. \\
  \roadmaplink{subsec:infinite_supports}{Arbitrary Countable Supports}
  & Extension of the construction to countable supports, completing the characterization.
  \end{roadmapentries} \\
\hline
\roadmapsection{\roadmaplink{sec:common_distribs}{Simulation of Common Distributions}}
& \begin{roadmapentries}
  \roadmaplink{subsec:subsets}{Random subsets}
  & Uniform subsets, restricted sampling, and an application to peer sampling. \\
  \roadmaplink{subsec:opt_uniforms}{Simulation of Uniforms}
  & Optimally generating a uniform integer in $\{1,\ldots,n\}$ from opaque-set draws. \\
  \roadmaplink{subsec:bernoulli}{Bernoulli and Geometric}
  & Sampling Bernoulli and geometric laws using subset membership tests.
  \end{roadmapentries} \\
\hline
\roadmapsection{\roadmaplink{simulation_bin}{Efficient Binomial Simulation}}
& \begin{roadmapentries}
  \roadmaplink{opt_unif_algs}{Integer-Drawing Model}
  & Efficient binomial count samplers when draws reveal integers in $\{1,\ldots,n\}$. \\
  \roadmaplink{algo_premier_doublon_sec}{First Duplicate Algorithm}
  & A permutation-based construction for a $1/n$ binomial subset. \\
  \roadmaplink{subsec:improved-duplicate}{Improved First-Duplicate}
  & A generation-tree construction that reduces the expected number of draws. \\
  \roadmaplink{subsec:binomial-extension}{Extension to the case $k \geq 2$}
  & A $k/n$ binomial subset sampler with an expected draw bound linear in fixed $k$ as $n$ grows.
  \end{roadmapentries} \\
\hline
\end{tabular}
\endgroup
\end{table}

\subsection{Paper's Roadmap}\label{subsec:outline}

To help readers navigate the paper, we provide a detailed roadmap in Table~\ref{tab:roadmap}, highlighting the main results and constructions of each subsection.


\section{Unknown Simulation} \label{sec:unknown}

We state the characterization with local fair bits and give the conditions under which a draw-only sampler exists.

\subsection{Preliminaries} \label{subsec:prelim}

We first introduce some basic notations and definitions, particularly because several conventions are sometimes commonly used for some of them. The symbols used to denote different objects will often be reused throughout the work to facilitate readability.

\paragraph*{Notations} 

The set $\{i, \dots, j\}$ of natural integers between $i$ and $j$ is denoted $\inter{i}{j}$ while the set of positive integers up to and including $n$ is denoted $\intn{n}=\inter{1}{n}$.
When we write $A \subseteq E$, the set $A$ is either a strict subset of or equal to $E$. 
A $k$-subset $A$ of $E$ is a subset of $E$ of size $k$, i.e., $A \subseteq E$ and $|A|=k$.

A \textit{permutation} on $E$ is one of the $|E|!$ possible ordered sequences containing all the elements of $E$; we refer to permutations ``of size $n$'' when $E = \intn{n}$.

The \textit{falling factorial} is denoted by $(n)_k$ and is defined by $$(n)_k = \prod_{i=0}^{k-1} (n-i) = n(n-1)\cdots(n-k+1).$$
For $0\leq k\leq n$, this is $(n)_k=n!/(n-k)!$. The empty product gives $(n)_0=1$.

\paragraph*{Probabilities on Discrete Domains}

The probability distributions handled in this work have a countable support. 
That is, the support of a probability distribution $\rho$, denoted $\supp(\rho)$, corresponds to the possible individual values taken by a random variable distributed according to $\rho$.
The notation $X \sim \rho$ means that the random variable $X$ follows the law $\rho$, i.e., $\pr(X = x) = \rho(x)$ for all $x \in \supp(\rho)$.

We will manipulate the following common discrete probability distributions:
\begin{itemize} 
    \item $\mathbf{\delta_x}$ denotes the Dirac distribution at $x$, i.e. $\supp(\delta_x) = \{x\}$ and $X \sim \delta_x$ means $\pr(X = x) = 1$.
    \item \textbf{\bernoulli{$p$}} denotes the Bernoulli distribution with parameter $0 \leq p \leq 1$, i.e. $\supp(\bernoulli{$p$}) \subseteq \{0,1\}$ and if $X \sim \bernoulli{p}$, then $\pr(X = 1) = p$ (also called probability of a \textit{success} of the Bernoulli) and $\pr(X = 0) = 1-p$ (probability of a \textit{failure}).
    \item \textbf{\bin{$n$}{$p$}} denotes the binomial distribution with parameters $n$ and $p$, i.e. $\supp(\bin{n}{p}) \subseteq \inter{0}{n}$ and if $X \sim \bin{n}{p}$, then $\pr(X = k) = \tbinom{n}{k}p^k(1-p)^{n-k}$.

A \textit{binomial subset} of probability $p$ (or $p$ binomial subset) of a set $V$ is a random subset of $V$ in which each element $v \in V$ has probability $p$ of being included, independently of the others.
    \item \textbf{\unif{$S$}} denotes the uniform distribution over the set $S$, i.e. $\supp(\unif{S}) = S$ and if $X \sim \unif{S}$, then we have $\pr(X = x) = 1/|S|$ for every $x \in S$.
\end{itemize}

\paragraph*{Computability and Probabilistic Algorithms}

We use in this work the classic notion of Church-Turing computability~\cite{church1936unsolvable,turing1936computable} abstracted as ``algorithms''. If $\mathcal{A}$ denotes an algorithm, then the notation $\mathcal{A}(x_1, x_2, \dots, x_\ell)$ denotes the return value of the algorithm $\mathcal{A}$ when its inputs are $x_1, x_2, \dots, x_\ell$, or $\bot$ if $\mathcal{A}$ does not terminate on $x_1, x_2, \dots, x_\ell$.
We will refer to \textit{deterministic} algorithms to explicitly state that $\mathcal{A}$ does not use randomness during its calculations, meaning $\mathcal{A}(x)$ is a deterministic function of $x$, for $x = x_1, x_2, \dots, x_\ell$.
When one or more of the inputs $X = X_1, X_2, \dots, X_\ell$ of a deterministic algorithm $\mathcal{A}$ are random variables, or when the algorithm $\mathcal{A}$ makes use of random draws, the value $\mathcal{A}(X)$ is also a random variable.
When $\mathcal{A}$ is deterministic, the distribution of $\mathcal{A}(X)$ is directly linked to the distribution of $X$: if $X$ follows the distribution $\rho$, then
we have
$$ \pr(\mathcal{A}(X) = y) = \sum_{x \,\in\, \supp(\rho) \st \mathcal{A}(x) = y} \rho(x).$$
An algorithm is said to be probabilistic or \textit{randomized} if during its computations, $\mathcal{A}$ uses a source of randomness independent of its input (whether or not its input is random).
To model the randomness used by a probabilistic algorithm, we assume that it has access to a primitive \texttt{flip()} which returns a uniform random bit independent of previous calls. This model corresponds to probabilistic Turing machines (see \eg{}~\cite{arora2009computational}), one definition of which allows access to a function \texttt{write()} that writes a uniform random bit on its computation tape. Other equivalent definitions include the ability to use an auxiliary tape initially filled with independent uniform bits or to make a random choice of transitions to use in a non-deterministic Turing machine. 

Any probabilistic algorithm $\mathcal{A}$ can be simulated by a deterministic algorithm $\tilde{\mathcal{A}}$ taking an infinite binary string $W$ as additional input and replacing the $i$-th call to \texttt{flip()} with reading bit $W_i$. For a finite binary string $w$, $\tilde{\mathcal{A}}(x; w)$ denotes the return value of $\tilde{\mathcal{A}}$ when the algorithm stops after reading exactly the string $w$ from the first bits of $W$, and we set $\tilde{\mathcal{A}}(x; w) = \bot$ otherwise. 

The distribution of $\mathcal{A}(X)$ is then given by:
$$\pr(\mathcal{A}(X) = y) = \sum_{n=0}^{\infty} \frac{1}{2^n}\sum_{w\in\{0,1\}^n} \pr(\tilde{\mathcal{A}}(X; w) = y).$$

The probabilistic algorithms studied here will always terminate with probability $1$. On the other hand, if the algorithms are required to terminate regardless of the results of calls to \texttt{flip()}, then even simple distributions such as $\bernoulli{1/3}$ cannot be simulated, which is way too restrictive.

Our samplers are \textit{Las Vegas} algorithms because they halt almost surely and have the exact target law. A \textit{Monte Carlo} guarantee allows error under a fixed running-time bound. Such a guarantee is insufficient for exact sampling, which requires the output law to equal the target law. The efficiency bounds in this paper concern the expected number of oracle draws.

\subsection{Characterization Theorem} \label{subsec:main_theorem}

A family of probability distributions over the natural numbers is denoted by $\rho=(\rho_n)_{n\geq a}$, where $a \geq 1$ is an integer that represents a \textit{known} lower bound on the value of $n$ and which we typically leave unspecified. From this point forward, we refer simply to a \textit{family} in place of ``family of probability distributions'' when there is no risk of ambiguity.
When $\rho = (\rho_n)_{n \geq a}$ represents such a family, $\supp(\rho)$ denotes the union of the supports of the distributions in $\rho$, i.e., $\supp(\rho) = \bigcup_{n \geq a} \supp(\rho_n)$.

To improve readability, we often maintain the following notations throughout: $\rho=(\rho_n)_{n\geq a}$ is the target family to be simulated (we use $\pi=(\pi_n)_{n\geq a}$ for the finite-support sampling routine), $V$ denotes the underlying concealed set of elements for random draws, $n \geq a$ is the size of this set, $k$ is an element of $\supp(\rho)$, and $m \in \inter{a}{n}$ represents a lower bound on $n$ acquired by the simulation algorithm.
We assume that the point masses are \textit{uniformly computable}~\cite{grzegorczyk1957definitions}. That is, given $n$, $k$, and a precision parameter $t$, an algorithm can approximate $\rho_n(k)$ within $2^{-t}$. Equivalently, if $n$ were supplied as input, a single probabilistic Turing machine could sample exactly from $\rho_n$ using fair bits.

\begin{notation}
We use $\eta(\rho,k)$ to denote the first value of $n$ at which $k$ appears in the support of $\rho_n$ for a given family of distributions $\rho = (\rho_n)_{n \geq a}$, i.e., $\eta(\rho,k) = \min \{ n \geq a \st k \in \supp(\rho_n) \}$.
\end{notation}

In the opaque-set model, the algorithm is given the lower bound $a$ and accesses the hidden set $V$ only through \draw{}. Each call returns an independent uniform element of $V$. The algorithm may store sampled labels and use them only for equality tests or, when sampling a subset of $V$, as elements of its output. In the draw-only model, the oracle draws are the only source of randomness. In the model with local fair bits (\S~\ref{subsec:local_alea}), calls to \texttt{flip()} also supply independent fair bits, independently of the oracle draws.

\begin{definition}\label{def:simulation}
A family $\rho=(\rho_n)_{n\geq a}$ is \emph{simulable} in a given model if there is a single algorithm $\mathcal{A}$ in that model with the following property. For every finite set $V$ with $n=|V|\geq a$, the run of $\mathcal{A}$ with the model's primitives on $V$ halts almost surely and returns $k$ with probability $\rho_n(k)$ for each $k\in\supp(\rho_n)$. We say that $\mathcal{A}$ simulates $\rho$.
\end{definition}

We now give the formal statement of Theorem~\ref{simulation_theorem_intro} from the introduction.

\begin{characterization-restatement}[Exact simulation with a witness-size exponent]
\labelrestatement{simulation_theorem_intro}{simulation_theorem}
Fix a known integer $a\geq 1$ and a family $\rho=(\rho_n)_{n\geq a}$ of probability distributions on $\mathbb{N}_0$ with uniformly computable point masses. The family is simulable in the opaque-set model with independent local fair bits if and only if there is a partial computable function $B$ with nonnegative integer values and domain exactly
$D_\rho=\{(w,k)\in\mathbb{N}_0^2 : w\geq a,\ \rho_w(k)>0\}$, such that
\begin{equation}\label{eq:witness-bound}
\rho_n(k)\geq n^{-B(w,k)}
\qquad \text{for every } (w,k)\in D_\rho \text{ and } n\geq\max\{2,w\}.
\end{equation}
\end{characterization-restatement}

\begin{remark}
If the first positive size $\eta(\rho,k)$ is computable on the union of supports $\supp(\rho)$, then $f(k)=B(\eta(\rho,k),k)$ is computable on that union and gives $\rho_n(k)\geq n^{-f(k)}$ for every $n\geq\max\{2,\eta(\rho,k)\}$. Conversely, given such an $f$, approximate $\rho_w(k)$ until a certified lower approximation is strictly positive, then return $B(w,k)=f(k)$. This search halts exactly on $D_\rho$ for eligible $w$, and $w\geq\eta(\rho,k)$ there. Thus computability of $\eta$ on $\supp(\rho)$ suffices for the characterization with an outcome-only exponent.
\end{remark}

Let us illustrate our characterization by a couple of examples.

\textit{Example 1:}
One of the most widely studied models of random graphs is the simple yet highly studied \textit{Erdős–Rényi} model~\cite{erdos1959random}. In a network whose topology is distributed as an Erdős–Rényi random graph, each possible edge is present independently with probability \( p \).  
Consider the case of a fixed \( 0<p<1 \), and suppose one aims to generate a neighborhood for a newly arriving node without knowing the value of \( n \) (the previous size of the network), while having access only to a uniform peer-sampling mechanism over existing participants.  
The theorem above establishes that this task is \textit{infeasible}. Indeed, suppose one could generate such a neighborhood \( N \). Then, its size \( |N| \) follows a binomial distribution with parameters \( n \) and \( p \). However, the probability that this distribution yields zero (i.e., the new node has no neighbors) is  $\binom{n}{0} p^0 (1-p)^{n-0} = (1-p)^n$, which decreases \textit{exponentially} as \( n \) grows.  

\textit{Example 2:} Let us also shortly present an illustrative distribution that fits our condition. Let $\mu_n(i) = \frac{1}{n^2}$ for $1 \leq i < n$ and $\mu_n(n) = 1-\frac{n-1}{n^2}$. For instance, the probability to generate $n$ according to $\mu_n$ is above 99.9\% for $n=1000$. According to our characterization theorem such a biased ``almost deterministic'' distribution is nevertheless simulable. Of course, the associated cost to obtain such precision on $n$ will be prohibitive in almost any application. 

The next two subsections describe the sampling transcripts used in the proof. The necessity proof appears in Theorem~\ref{unsimulability_theorem}. The sufficiency proof uses a finite sampling routine (Theorem~\ref{finite_supports_theorem}) within a staged construction for arbitrary countable supports (Theorem~\ref{infinite_supports_theorem}).

\subsection{Formalization of the Sampling Model} \label{subsec:sampling_model}

In the draw-only model, the algorithm's decisions depend on the equality pattern of the labels it has drawn.

The first call to \draw{} always produces the same one-label pattern. Upon the second call, there are only two possibilities for \textit{sequences} from the perspective of the algorithm: either the draw returns the same element as the first (which occurs with probability \( 1/n \)), or a new element is obtained (with probability \( 1-1/n \)). For $n\geq 3$, there are five patterns after three draws, namely $111$, $112$, $121$, $122$, and $123$, with labels numbered in order of first appearance. There are $15$ patterns after four draws when $n\geq 4$. In general, all patterns of length $\ell$ are realizable when $n\geq\ell$.

Thus, after \( m \) calls to the \draw{} function, all the information accumulated by the algorithm is encoded in the sampling sequence, i.e., a sequence of \( m \) non-zero integers where the \( i \)-th element is at most one more than the maximum of the first \( i-1 \). Furthermore, regardless of \( m \), the sequence can contain no more than \( n = |V| \) distinct elements. We will call such a sequence a \textit{sequence of draws} on \( n \), and we will denote \( |s| \) as its length (or size) and \( ||s|| \) as the number of distinct elements forming it, which is the maximum entry when $s$ is nonempty.

\begin{definition}
A sequence of draws on $n$ is a finite sequence $s$ of positive integers with $||s||\leq n$ and $s_i\leq 1+\max\{s_1,\ldots,s_{i-1}\}$ for $1\leq i\leq |s|$, with the maximum of the empty prefix taken to be zero. The empty sequence represents zero calls to \draw{} and has $|s|=||s||=0$.
\end{definition}

\begin{remark}
For lengths \( m \) at most equal to \( n \), the number of sequences of draws on \( n \) of length \( m \) is counted by the Bell numbers or exponential numbers (\oeis{A000110}\footnote{\url{https://oeis.org/A000110}.}), which correspond, among other things, to the number of ways to partition a set of \( m \) labeled elements. There exists a simple bijection to see this: in a sequence \( s \) on \( n \) with \( m = |s| \), \( s_i \) indicates the number of the subset of element \( i \in \intn{m} \) in the partitioning. This correspondence indicates that the sequences of draws are in bijection with partitions into at most \( n \) parts. These partitions are counted by a partial sum of Stirling numbers of the second kind \( \sum_{k=0}^{n} \stirling{m}{k} \), see~\oeis{A102661}\footnote{\url{https://oeis.org/A102661}.}.
\end{remark}

Let \( \mathcal{S}^n = \bigcup_{m \geq 0} \mathcal{S}^n_m \) be the set of all sequences of draws on \( n \), where \( \mathcal{S}^n_m \) is the set of such sequences of length \( m \). We note that \( \mathcal{S}^n \subseteq \mathcal{S}^{n+1} \).

We denote \( \mathcal{S} = \bigcup_{n \geq 1} \mathcal{S}^n \) as the set of all potential sequences of draws.

For a draw-only algorithm $\mathcal{A}$, write $f_{\mathcal{A}}(s)=k$ when $\mathcal{A}$ consumes exactly the draw sequence $s$ and halts with output $k$. The halting sequences are prefix-free because $\mathcal{A}$ stops on the first halting prefix. They can be enumerated by dovetailing the computations on finite sequences.

To each sequence of draws \( s \) on \( n \), we can associate a probability \( \pr_n(s) \) of obtaining the sequence from calls to the primitive \draw{} when the draws are uniform and independent over the set \( V \).

\begin{lemma} \label{sequence_proba}
The probability of obtaining the sequence of draws \( s \) is given by
$$\pr_n(s) = \frac{(n)_{||s||}}{n^{|s|}},$$
with $(n)_0=1$, so the empty sequence has probability $1$.
\end{lemma}

\begin{proof}
Among the $n^{|s|}$ equally likely sequences of draws, each realization of $s$ corresponds to an injective assignment of its $||s||$ distinct labels to elements of $V$, giving $(n)_{||s||}$ realizations.
\end{proof}

\begin{definition}
Let \( \pr_n(\mathcal{A},k) \) be the probability, under the assumption that the underlying set \( V \) is of size \( n \), that the algorithm \( \mathcal{A} \) returns the value \( k \), i.e.,
$$\pr_n(\mathcal{A},k) = \sum\limits_{s \in \mathcal{S}^n \,|\, f_\mathcal{A}(s) = k} \pr_n(s).$$
\end{definition}

\subsection{Model of Draws with Local Randomness} \label{subsec:local_alea}

A \textit{draw-flip} sequence $s$ records the results of calls to the two primitives in order. The subsequence of draws is a sequence of draws as defined above, and the bits are marked to distinguish them from label indices. Let $|s|_d$ be the number of draws, $|s|_f$ the number of bits, and $||s||$ the number of distinct labels. A sequence may contain only bits or be empty. Write $\mathcal{F}^n$ for sequences with at most $n$ distinct labels.

For a fixed algorithm, $f_{\mathcal{A}}(s)=k$ means that the algorithm issues the calls recorded in $s$ and halts with output $k$ after consuming exactly the recorded results. For such a transcript, independence and Lemma~\ref{sequence_proba} give
\[
\pr_n(s)=\frac{(n)_{||s||}}{n^{|s|_d}}\,2^{-|s|_f}
\qquad(n\geq \max\{a,||s||\}).
\]
The same formula applies in the draw-only model by taking $|s|_f=0$.

\begin{lemma}\label{inclusion_of_supports}
In either model, a halting transcript with $d$ distinct labels can return only an outcome in $\supp(\rho_{\max\{a,d\}})$ if the algorithm simulates $\rho$. In particular, $\supp(\rho_n)\subseteq\supp(\rho_{n+1})$ for all $n\geq a$.
\end{lemma}

\begin{proof}
The least eligible size at which the transcript can occur is $b=\max\{a,d\}$, which equals $a$ for a transcript with zero draws. The transcript has positive probability at every size $n\geq b$. If it outputs $k$, exact simulation gives $\rho_n(k)\geq\pr_n(s)>0$ at all those sizes. If $\rho_n(k)>0$, some finite halting transcript at size $n$ outputs $k$, and the same transcript has positive probability at size $n+1$.
\end{proof}

We call families with nested supports \textit{valid}. For example, a sampler cannot return the exact size on every eligible set, since the point masses at successive sizes have disjoint supports.

However, as long as $n \geq 2$, calls to the \texttt{flip()} primitive can be simulated solely from calls to the \draw{} function, and this without having access to $V$. To simulate i.i.d. uniform bits, we can use e.g. the well-known \textit{Von Neumann extractor} as described in \S~\ref{subsec:related_work}. 
In our case, an event with probability $1/n$ can be easily generated by drawing two elements from $V$, and returning $1$ if they are identical. 
Note that there are more efficient methods, and Peres's iterated von Neumann extractor~\cite{peres1992iterating} approaches the entropy bound arbitrarily closely.

The following proposition clarifies the equivalence between the presented models.

\begin{proposition} \label{draw_flip_equivalence}
A family $\rho=(\rho_n)_{n\geq a}$ is simulable in the draw-only model if and only if it is simulable with local fair bits and, when $a=1$, $\rho_1$ is a point mass.
\end{proposition}

\begin{proof}
A draw-only algorithm is also an algorithm in the model with local fair bits. If $a=1$, all draws on a singleton give the same label, so the draw-only computation is deterministic there and must return a fixed outcome.

For the converse, if $a\geq 2$, replace calls to \texttt{flip()} with the extractor described above, using fresh draws for each call. If $a=1$, suppose that $\rho_1=\delta_x$ and let $\mathcal{A}$ be a simulator with local fair bits. Choose a finite halting transcript $s_0\in\mathcal{F}^1$ that returns $x$, which exists because $\mathcal{A}$ returns $x$ almost surely at size $1$. Write $w$ for the bit subsequence of $s_0$.

We propose to replace $\mathcal{A}$ with another simulation algorithm $\mathcal{A}'$, which also simulates $\rho$ in our \textit{draw-flip} model. The algorithm $\mathcal{A}'$ is identical to $\mathcal{A}$, except that we apply an \textit{exclusive or} (XOR) with $w$ on the first $|w|$ bits returned by \texttt{flip()}. Regardless of $w$, the bits considered by $\mathcal{A}'$ are uniform and independent as long as the results of the \texttt{flip()} are themselves uniform and independent. Therefore, the distribution of the return values of $\mathcal{A}'$ is identical to that of $\mathcal{A}$, so $\mathcal{A}'$ indeed simulates $\rho$.

We note that $\mathcal{A}'$ halts and returns $x$ on a sequence $s$ where all flips returned $0$, and all elements drawn from $V$ are identical. Based on this observation, we will simulate $\mathcal{A}'$ in the \textit{draw}-only model by simulating uniform bits via draws from $V$, with $n= |V|$, such that the simulation produces only $0$s when $V$ is of size $1$ (unlike the Von Neumann extractor, which just loops in the case $p=1$).

We propose the following bit extractor: an element $b$ is first identified by a first call to the primitive \draw{}, then,
\begin{enumerate}
\item the extractor draws an element from $V$, and if it is $b$, it returns $0$; otherwise, we have identified a second element $b' \not= b$;
\item the extractor draws elements from $V$ as long as they are equal to $b$; if the last drawn element is $b'$, it returns $1$, otherwise we start again from step $1$.
\end{enumerate}

For each extraction attempt with $n\geq 2$, we have
\begin{itemize}
\item $\pr_n(\text{``return 0 for the current step''}) = 1/n$
\item $\pr_n(\text{``return 1 for the current step''}) = (1-1/n) \cdot 1/(n-1) = 1/n$
\item $\pr_n(\text{``restart''}) = 1 - 2/n$
\end{itemize}

Thus, the extractor terminates with probability $1$, and operates as a rejection algorithm, leading to $\pr_n(\text{``return 0''}) = \pr_n(\text{``return 1''}) = 1/2$.

Note that when $V$ is of size $1$, $\pr(\text{``return 0''}) = 1$.

Replace each call to \texttt{flip()} in $\mathcal{A}'$ with a fresh invocation of the extractor. For $n\geq 2$, each invocation uses fresh draws, giving an independent fair bit conditional on the past, and future oracle draws remain independent. For $n=1$, each invocation returns zero, so the XOR supplies the bits of $w$ and the simulator follows $s_0$ and returns $x$.

\end{proof}

\begin{remark}
In the previous proof, we did not seek to improve the efficiency of the extractor because only simulability was pursued.
\end{remark}

The characterization below uses the model with local fair bits. Proposition~\ref{draw_flip_equivalence} gives the corresponding condition in the draw-only model.

\section{Characterization of simulable distributions} \label{sec:chracterization}

We prove in this section our characterization of simulable distributions. 
We first establish that any distribution containing elements whose probabilities decay faster than polynomially with the size of the underlying unknown set $V$ is infeasible to generate. 
We then use a finite two-step routine in a staged sampler to prove sufficiency of the witness-size condition.  

\subsection{Results of Non-Simulability} \label{subsec:unsimulability}

We already know that certain families, called \textit{invalid}, are not simulable because they do not have supports that are inclusively contained within each other. Furthermore, we can characterize, among the valid families, a class of non-simulable distribution families. These families $(\rho_n)_{n \geq a}$ have probabilities $\rho_n(k)$ that tend too quickly (i.e., super-polynomially) towards $0$ as $n$ tends to infinity, and this is true for at least one element $k$ that is part of the support of $\rho$.

Let us introduce an illustrative example that shows why the result intuitively holds: let us show why the family of distributions $\bin{n}{1/2} = (b_n)_{n \geq 2}$ is not simulable. Suppose there exists some algorithm $\mathcal{A}$ simulating $(b_n)_{n \geq 2}$. At size $2$, $b_2(0)>0$, so $\mathcal{A}$ must return $0$ on some finite \textit{draw-flip} sequence containing at most two distinct labels from $V$. Let $s$ be such a sequence, $\alpha$ its length, and $\pr_n(s) \geq 1/n^\alpha$ the probability of obtaining $s$. Therefore, $$\pr_n(\mathcal{A}, 0) \geq \pr_n(s) \geq 1/n^\alpha > b_n(0) = 1/2^n,$$ for sufficiently large $n$. The same type of reasoning easily extends to $\bin{n}{p}$ for $n \geq a$, simply by considering a halting transcript feasible at size $a$.

We generalize the previous intuition to any family of distributions $(\rho_n)_{n \geq a}$ in which some outcomes become less probable too quickly as $n$ increases. Here, "too quickly" means faster than polynomially.

\begin{theorem} \label{unsimulability_theorem}
If a family $\rho=(\rho_n)_{n\geq a}$ is simulable, there exists a partial computable exponent $B$ with domain $D_\rho$ satisfying \eqref{eq:witness-bound}.
\end{theorem}

\begin{proof}
Fix a simulator $\mathcal{A}$. Given $(w,k)$ with $w\geq a$, dovetail the finite computations of $\mathcal{A}$ on a canonical $w$-element set, branching over the $w$ possible results of each draw and the two results of each fair bit. Search for a halting computation that outputs $k$. Each such computation has positive probability, and every run returning $k$ has a finite halting transcript. Thus the search succeeds exactly when $\rho_w(k)>0$. For $w<a$, let the search run forever.

Suppose a computation found by the search uses $d$ draws and $b$ bits. Its equality pattern uses at most $w$ distinct labels and can be realized on any $V$ of size $n\geq w$. Under any fixed compatible assignment of labels, the prescribed draws and bits occur with probability $n^{-d}2^{-b}$. They lead to the same output because $\mathcal{A}$ uses labels only through equality. For $n\geq\max\{2,w\}$, this gives
\[
\rho_n(k)\geq n^{-d}2^{-b}\geq n^{-(d+b)}.
\]
Return $B(w,k)=d+b$.
\end{proof}

\begin{corollary}
If a family $\rho = (\rho_n)_{n \geq a}$ is simulable, then for every $k \in \supp(\rho)$, there exists a constant $\beta = \beta(k)$, such that $\rho_n(k) = \Omega(1/n^{\beta})$.
\end{corollary}

\begin{remark}
The principle of inclusion of supports is directly derived from Theorem~\ref{unsimulability_theorem}.
\end{remark}

\subsection{A Finite Sampling Routine} \label{subsec:simulable}

\subsubsection{Two-Step Algorithm Scheme} \label{subsec:2steps}

We first describe the two-step scheme for a family $\rho=(\rho_n)_{n\geq a}$ with finite nested supports.

The scheme is as follows:
\begin{enumerate}
\item In the first step, the algorithm ``guesses'' a value $m$ for $n$, the size of $V$, and this value is \textit{realistic} in the sense that $m \in \inter{a}{n}$;
\item In the second step, the algorithm returns $k \in \supp(\rho_m)$ with probability $p_m(k)$, depending only on $k$ and $m$.
\end{enumerate}

To simplify the notation, we set $p_m(k) = 0$ for $k \not\in \supp(\rho_m)$.

The first step of an algorithm following the described scheme is realized by drawing uniform elements from $V$ until a decision is made for $m$, while the second step uses only uniform bit draws. We do not constrain how the first step is resolved but only require that the second depends solely on $m$ and not on the entire sequence $s$ drawn in the first step. In particular, the algorithms presented subsequently will always set $m = ||s||$ and will only return values from $\supp(\rho_{||s||})$.

The idea behind this algorithm scheme is that if we properly \textit{adjust} the distribution $p_m(k)$ of the integer returned after the estimation ``$n=m$,'' by summing over the possible values of $m$, we can obtain the target distribution. When the estimation is $a$, the algorithm has no choice but to return $k$ with probability $\rho_a(k)$.

For a two-step algorithm, we denote by \textit{first step probability} $\ell_n(m)$, the probability of obtaining $m$ at the end of the first step, assuming $|V|=n$, and by \textit{second step probability} $p_m(k)$, the probability of returning $k$ after choosing $m$ in the first step.

It is not difficult to realize that for all algorithms following this scheme and simulating a certain family $\rho$, the probabilities $p_m(k)$ follow a specific recurrence depending on both $\rho$ and the $\ell_n(m)$ values.

\begin{proposition}\label{reccurence_scheme}
Let $\mathcal{A}$ be a two-step algorithm simulating the family $\rho = (\rho_n)_{n \geq a}$, with first step probability $\ell_n(m)$ and second step probability $p_m(k)$. Then for all $m\geq a$ with $\ell_m(m)>0$ and all $k\in\supp(\rho_m)$, $p_m(k)$ follows the following recurrence scheme: $$p_m(k) = \frac{\rho_m(k) - \sum\limits_{j=a}^{m-1} \ell_m(j) p_j(k)}{\ell_m(m)}.$$
\end{proposition}

\begin{proof}
The recurrence follows directly from the law of total probability for the random variable $m$: $$\pr_n(\mathcal{A},k) = \sum\limits_{m=a}^{n}\ell_n(m) p_m(k) = \sum\limits_{m=a}^{n-1}\ell_n(m) p_m(k) + \ell_n(n) p_n(k),$$ where $\pr_n(\mathcal{A},k) = \rho_n(k)$.

\end{proof}

The recurrence yields the desired output law whenever $\ell_m(m)>0$ and its coefficients define a probability distribution for every $m$. The main issue in the following construction is to ensure nonnegativity.

\subsubsection{Simulation of Families with Finite Supports} \label{subsec:finite_supports}

\begin{figure}[tbp]
\centering
\begin{minipage}[c]{.64\linewidth}
\setlength{\intextsep}{0pt}
\begin{algorithm}[H]
\caption{\textsc{Finite sampling routine for $\pi_n$}}
\label{finite_support_simulation_algorithm}
\small
\begin{algorithmic}
\Statex $\triangleright$ We assume $n=|V|\geq a$.
\State $D \leftarrow \emptyset$ 
\While{$|D| \not= a$}
    \State $d \leftarrow $ \draw{}
    \State $D \leftarrow D \cup \{ d \}$
\EndWhile
\State $e \leftarrow 0$
\Repeat
    \State $x \leftarrow $ \draw{}
    \If{$x \in D$}
        \State $e \leftarrow e+1$
    \Else
        \State $D \leftarrow D \cup \{x\}$ 
        \State $e \leftarrow 0$
    \EndIf
\Until{$e \geq \alpha(|D|)$}
\State $m \leftarrow |D|$
\State Compute $(p_j(x))_{x\in\supp(\pi_j)}$ for $j=a,\ldots,m$ using \eqref{eq:finite-sampling-recurrence}
\State \Return a sample from $(p_m(x))_{x\in\supp(\pi_m)}$ using fair bits
\end{algorithmic}
\end{algorithm}
\end{minipage}\hfill
\begin{minipage}[c]{.33\linewidth}
  \centering
  \inlinefigure{\linewidth}{2pt}{%
\definecolor{ink}{HTML}{1E2933}
\definecolor{muted}{HTML}{475764}
\definecolor{rule}{HTML}{7E909A}
\definecolor{earlierone}{HTML}{DDECF1}
\definecolor{earliertwo}{HTML}{C3DCE4}
\definecolor{earlierthree}{HTML}{A9CCD7}
\definecolor{remainder}{HTML}{FAE9C9}
\definecolor{remainderink}{HTML}{84581D}

\begin{tikzpicture}[
  font=\sffamily\footnotesize,
  text=ink,
  guide/.style={draw=rule,line width=.45pt}
]
  \node[align=center] at (2.13,.34)
    {Wait for enough consecutive\\
     repeat draws to guarantee\\
     \(p_n(x)>0\) for each supported \(x\).};
  \node at (2.13,-.59) {Target mass \(\pi_n(x)\)};
  \draw[guide] (0,-.98) -- (0,-.83) -- (4.26,-.83) -- (4.26,-.98);

  \fill[earlierone] (0,-1.10) rectangle (.70,-1.69);
  \fill[earliertwo] (.70,-1.10) rectangle (1.26,-1.69);
  \fill[earlierthree] (1.26,-1.10) rectangle (2.06,-1.69);
  \fill[remainder] (2.06,-1.10) rectangle (4.26,-1.69);
  \draw[guide] (0,-1.10) rectangle (4.26,-1.69);
  \foreach \x in {.70,1.26,2.06}
    \draw[guide] (\x,-1.10) -- (\x,-1.69);
  \node at (.35,-1.395) {\(a\)};
  \node at (.98,-1.395) {\(\cdots\)};
  \node at (1.66,-1.395) {\(n-1\)};
  \node at (3.16,-1.395) {\(n\)};

  \node[text=muted] at (1.03,-1.99) {Earlier stops};
  \node[text=remainderink] at (3.16,-1.99) {Remaining mass};
  \node at (1.03,-2.73) {\(\displaystyle\sum_{m=a}^{n-1}\ell_n(m) p_m(x)\)};
  \node at (3.16,-2.73) {\(\ell_n(n) p_n(x)\)};
  \draw[-{Latex[length=1.6mm]},draw=remainderink,line width=.55pt]
    (3.16,-3.00) -- (3.16,-3.35);

  \node[fill=remainder,draw=remainderink,line width=.5pt,rounded corners=2pt,
        minimum width=4.26cm,inner ysep=5pt,align=center] at (2.13,-4.04)
    {At stop \(n\), sample \(x\) with\\[2pt]
     \(\displaystyle p_n(x)=\frac{\text{remaining mass}}{\ell_n(n)}\)};
  \node[font=\sffamily\scriptsize,text=muted,align=center] at (2.13,-5.20)
    {\(\ell_n(n)\) is the chance of reaching \(n\)\\before the routine stops.};
\end{tikzpicture}%
}
  \caption{Probability correction at true size $n$. The routine applies
    the same calculation at the observed stopping size $m=|D|$.}
  \label{fig:finite-sampling-remainder}
\end{minipage}
\end{figure}

\begin{theorem} \label{finite_supports_theorem}
Let $\pi=(\pi_n)_{n\geq a}$ have uniformly computable point masses on a finite alphabet and nested supports. Suppose the sampler is given a procedure that, on input $m\geq a$, halts with the complete list $\supp(\pi_m)$, and a table of nonnegative integer exponents $F(x)$ for the possible labels. Assume $\pi_n(x)\geq n^{-F(x)}$ whenever $n\geq 2$ and $x\in\supp(\pi_n)$. Then Algorithm~\ref{finite_support_simulation_algorithm} simulates $\pi$.
\end{theorem}

\begin{proof}
Collect $a$ distinct labels, which takes almost surely finite time. At $m$ distinct labels, stop if the next $\alpha(m)$ draws are all among them. If a new label appears first, increment $m$ and restart the count. Set
\begin{equation}\label{algo_alpha}
\Gamma(m)=\max_{x\in\supp(\pi_m)}F(x),
\qquad \alpha(m)=m^2(\Gamma(m)+1).
\end{equation}
At observed size $m$, the algorithm runs the list procedure at $m$ and takes the maximum of the exponents in the table for the returned labels. This computes the integer threshold using $m$ alone. The procedure supplies information beyond finite support and computable point masses, since numerical approximations alone need not certify that a mass is zero. In the staged construction below, the completed witness computations supply both the list and the exponents.

At true size $n$, conditional on reaching $j$, the set of observed labels stays fixed until a new label appears. Each fresh draw hits that set with probability $j/n$, so the conditional stopping probability is $q_n(j)=(j/n)^{\alpha(j)}$. To stop at $m$, the routine must pass through each size $j=a,\ldots,m-1$ without stopping and then stop at $m$. Thus the unconditional stopping probability is
\begin{equation}\label{algo_lmn}
\ell_n(m)=q_n(m)\prod_{j=a}^{m-1}(1-q_n(j)).
\end{equation}
The empty product is $1$. At $m=n$, the routine stops upon reaching $n$ after $\alpha(n)$ further draws, so $q_n(n)=1$ and $\ell_n(n)=\prod_{j=a}^{n-1}(1-q_n(j))>0$. This is the probability of reaching $n$. After the first $a$ labels are collected, each reached size uses finitely many draws, and the stopping probabilities sum to $1$.

For $n>m$, write $d=n-m\geq 1$. Bernoulli's inequality gives $(n/m)^m\geq 1+d$ and $(1+d)^m\geq 1+md\geq n$. Therefore $(n/m)^{m^2}\geq n$, so
\[
\ell_n(m)\leq q_n(m)\leq n^{-(\Gamma(m)+1)}.
\]

In the second step, use Proposition~\ref{reccurence_scheme} at each hypothetical size up to the observed $m$. At size $r\in\{a,\ldots,m\}$, compute
\begin{equation}\label{eq:finite-sampling-recurrence}
p_r(x)=\frac{\pi_r(x)-\sum_{j=a}^{r-1}\ell_r(j) p_j(x)}{\ell_r(r)}
\qquad (x\in\supp(\pi_r)).
\end{equation}
Set $p_r(x)=0$ outside the listed support. All the $\ell_r(j)$, including the denominator $\ell_r(r)$, are the unconditional probabilities from \eqref{algo_lmn} evaluated at the hypothetical size $r$. Their computation requires only the thresholds at sizes up to $r$.

By induction on $m$, the coefficients $p_m(x)$ form a distribution supported on $\supp(\pi_m)$. An absent label is absent at all smaller sizes by nesting, so its coefficient is zero. For $x\in\supp(\pi_m)$, any earlier term with $p_j(x)>0$ has $\Gamma(j)\geq F(x)$ and $p_j(x)\leq 1$ by induction. If $m>a$, the total correction is bounded by
\[
\sum_{j=a}^{m-1}\ell_m(j) p_j(x)
\leq (m-a)m^{-(F(x)+1)}\leq m^{-F(x)}\leq\pi_m(x).
\]
At $m=a$, the correction is an empty sum. The coefficients are therefore nonnegative, and summing the recurrence gives $1$ since $\sum_{j=a}^m\ell_m(j)=1$ and the earlier distributions each sum to $1$.

The coefficients are computable from finite sums and the positive rational denominator $\ell_m(m)$. To sample them exactly, compare a uniform binary fraction generated by fair bits with the computable cumulative probabilities. The fraction almost surely differs from every boundary, so finite precision eventually settles the result. Averaging over the first-step stopping probabilities recovers $\pi_n$ by the recurrence at $m=n$.
\end{proof}

\subsection{Simulation with Arbitrary Countable Supports} \label{subsec:infinite_supports}

\textit{Example 3.}
The geometric law $\rho_n(k)=n^{-k}(1-1/n)$ on $k\geq 0$, with $a=2$, is simulable by counting how many consecutive draws after the first match its label before seeing a different one. A single two-step sampler of the form in \S~\ref{subsec:2steps} cannot simulate it. At size $2$ the first step selects $2$ almost surely, so some finite stopping transcript at size $2$ also occurs with positive probability at size $3$. Thus $\ell_3(2)>0$ and the law at size $3$ would have to satisfy $\rho_3(k)\geq\ell_3(2)\rho_2(k)$ for every $k$. The ratio $\rho_3(k)/\rho_2(k)$ tends to zero as $k$ grows.

Even a finite support may be unavailable as a list when only its point masses are computable. The witness-size exponent lets us build finite auxiliary laws whose supports are known at each stage.

\begin{theorem} \label{infinite_supports_theorem}
If a family $\rho=(\rho_n)_{n\geq a}$ with uniformly computable point masses admits a partial computable exponent $B$ with domain $D_\rho$ satisfying \eqref{eq:witness-bound}, then $\rho$ is simulable.
\end{theorem}

\begin{proof}
At stage $s\geq 1$, run $B(w,k)$ for $s$ steps on each pair with $a\leq w\leq a+s$ and $0\leq k\leq s$. This finite search uses the outcome labels in $\mathbb{N}_0$ directly. For each $k$ with a completed computation, let $w_s(k)$ be the smallest completed witness size. At a hypothetical size $n$, the active set $A_s(n)$ consists of the labels with a completed witness $w_s(k)\leq n$. Every such label has positive mass at $n$ by the domain condition and \eqref{eq:witness-bound}. The search ranges and time budgets grow with $s$, so $A_s(n)\subseteq A_{s+1}(n)$. If $\rho_n(k)>0$ and $B(n,k)$ halts in $t$ steps, then $k\in A_s(n)$ for every $s\geq\max\{1,n-a,k,t\}$. Thus the active sets exhaust $\supp(\rho_n)$ for each eligible $n$.

Set $r_{0,n}(k)=\rho_n(k)$. At stage $s$, allocate mass $u_{s,n}(k)=r_{s-1,n}(k)/2$ for an active $k$, and $u_{s,n}(k)=0$ otherwise. Let $r_{s,n}(k)=r_{s-1,n}(k)-u_{s,n}(k)$ and set
\[
R_{s,n}=1-\sum_{t=1}^s\sum_k u_{t,n}(k),\qquad R_{0,n}=1.
\]
The allocation sums are finite, and summing the residual masses gives $R_{s,n}=\sum_{k\geq 0}r_{s,n}(k)$. Since a stage spends at most half the remaining mass, $R_{s,n}\geq R_{s-1,n}/2\geq 2^{-s}$. Conditional on reaching stage $s$, use the finite law
\[
\pi_{s,n}(k)=\frac{u_{s,n}(k)}{R_{s-1,n}},
\qquad
\pi_{s,n}(\mathsf{continue})=\frac{R_{s,n}}{R_{s-1,n}},
\]
where $\mathsf{continue}$ is a separate symbol. Its support is the active set at size $n$ together with $\mathsf{continue}$, so it is effectively known and nested in $n$. The point masses are uniformly computable by the effective lower bound on $R_{s-1,n}$. Since $R_{s-1,n}\leq 1$ and each stage spends at most half of any label's mass, an active $k$ at $n\geq 2$ satisfies
\[
\pi_{s,n}(k)\geq 2^{-s}\rho_n(k)
\geq n^{-(s+B(w_s(k),k))}.
\]
The continuation probability is at least $1/2$, so exponent $1$ suffices for that symbol. At stage $s$, the finite routine receives the table $F_s(k)=s+B(w_s(k),k)$ for labels with completed witnesses, and $F_s(\mathsf{continue})=1$. Its list procedure at a hypothetical size $m$ returns $A_s(m)$ together with $\mathsf{continue}$. Thus the threshold is computed from the stage data and the observed size, without a zero test on the target point masses. Each stage makes one invocation of the finite routine with fresh randomness. That invocation terminates almost surely by Theorem~\ref{finite_supports_theorem}, even if $A_s(n)$ is empty and the stage law assigns all mass to $\mathsf{continue}$. An ordinary label ends the sampler, and $\mathsf{continue}$ advances it to stage $s+1$.

Stage $1$ is reached with probability $1=R_{0,n}$. If stage $s$ is reached with probability $R_{s-1,n}$, the probability of advancing to stage $s+1$ is $R_{s-1,n}\pi_{s,n}(\mathsf{continue})=R_{s,n}$. The unconditional probability of returning $k$ at stage $s$ is therefore $R_{s-1,n}\pi_{s,n}(k)=u_{s,n}(k)$. For each $k$ of positive mass, $r_{s,n}(k)$ tends to zero because it halves at every stage once $k$ is active. For a zero-mass label it is zero throughout. Summing the successive allocations gives $\sum_{s\geq 1} u_{s,n}(k)=\rho_n(k)$.

To see that the sampler terminates almost surely at each eligible $n$, fix any $\varepsilon>0$ and take a finite subset $K\subseteq\supp(\rho_n)$ with mass at least $1-\varepsilon$. There is a stage $S$ at which every label in $K$ is active. After $\ell$ further stages their total residual mass is at most $2^{-\ell}$, while the residual mass outside $K$ is at most $\varepsilon$. Hence $R_{S+\ell,n}\leq 2^{-\ell}+\varepsilon$ and $R_{s,n}$ tends to zero. If $\rho_n$ has finite support, take $K=\supp(\rho_n)$ to get $R_{S+\ell,n}=2^{-\ell}R_{S,n}$. The sampler uses the same stage rule for every $n$.
\end{proof}

Theorems~\ref{unsimulability_theorem} and~\ref{infinite_supports_theorem} together prove Theorem~\ref{simulation_theorem}.

\section{Simulation of Common Distributions} \label{sec:common_distribs}

The characterization gives a general way to construct an exact sampler whenever the witness-size condition holds. For specific distributions, the structure of the target law can give a much smaller expected number of oracle draws. We start with sampling from a restricted set by rejection and collecting a fixed number of distinct labels. These operations let us build subsets and test membership, and restricted draws will be used to combine binomial subsets in Section~\ref{simulation_bin}. The uniform-integer example also shows how the labels seen before a repeat can give a size-dependent output.

\subsection{Random subsets and Uniform Peer-to-Peer Partial Views} \label{subsec:subsets}

\paragraph{Uniform $k$-subsets}

Perhaps the most useful distribution to simulate is the one that samples a $k$-subset of $V$ uniformly at random for a given constant $k$. This can serve as a building block for maintaining P2P overlay networks by updating the nodes' partial views, or be used more generally in sample-based applications.

Since we assume that \draw{} returns a single element of $V$, the primitive must be called iteratively to construct the desired subset, which may result in duplicate samples.  
To handle these duplicates, one may use a well-known method called ``sampling by rejection,'' which we will employ later. The key idea is that to generate a uniform element from $A \subseteq B$ using a uniform sampler over $B$, one simply resamples over $B$ until obtaining an element of $A$. 

It is easy to see that each element $a \in A$ is then equiprobable:
$$\pr(X = a) = \sum_{n=0}^{\infty} \left(1-\frac{|A|}{|B|}\right)^n \frac{1}{|B|} = \frac{1}{|B|} \cdot \frac{|B|}{|A|} = \frac{1}{|A|}.$$

For instance, one can sample over $V \setminus W$ as follows:
\begin{algorithmic}
\Repeat \State $x \leftarrow$ \draw{}
\Until{$x \not\in W$}
\State \Return $x$
\end{algorithmic}

For convenience, we will use the notation $\rva(V \setminus W)$ to refer to the above sampler, which generates a uniform element of $V \setminus W$ using the rejection method, provided that $V \setminus W \neq \emptyset$. The number of calls to \draw{} follows a geometric distribution with expectation $n/(n-k)$ when $|W| = k$, approaching a single call asymptotically when $k = \bigo(1)$.

To construct a uniform $k$-subset, we simply iterate the above sampler, assuming $|V| \geq k$:
\begin{algorithmic}
\State $S \leftarrow \emptyset$
\Repeat \State $S \leftarrow S \cup \{ \rva(V \setminus S) \}$
\Until{$|S| = k$}
\State \Return $S$
\end{algorithmic}

If we denote $S_i$ as the $i$-th element added to $S$, the probability of obtaining a particular subset $\mathcal{S} \subseteq V$ with $|\mathcal{S}| = k$ is:
$$\pr(S = \mathcal{S}) = \sum_{\sigma \text{ permutations of } \mathcal{S}} \pr(S_1 = \sigma_1, S_2 = \sigma_2, \dots, S_k = \sigma_k).$$

The sampler $\rva(V \setminus S)$ ensures that $\pr(S_1 = \sigma_1) = 1/n$. Given that $S_1 = \sigma_1$, the next element $S_2$ is chosen uniformly from $V \setminus \{s_1\}$, so $\pr(S_2 = \sigma_2 \mid S_1 = \sigma_1) = 1/(n-1)$. Iterating this reasoning, we obtain:
$$\pr(S = \mathcal{S}) = k! \cdot \frac{1}{n} \cdots \frac{1}{n-(k-1)} = \frac{1}{\tbinom{n}{k}}.$$

The expected number of calls to \draw{} is given by:
$$\sum_{i=0}^{k-1} \frac{n}{n-i} = n \cdot (H_n - H_{n-k}),$$
where $H_n$ is the harmonic number of order $n$, i.e., $H_n = \sum_{i=1}^{n} 1/i$.  
This is bounded by $kn/(n-k+1)$ for $1\leq k\leq n$ and is $k+\bigo(1/n)$ for fixed $k$.

\paragraph{Inverted partial views}
Consider an overlay on $V\cup\{u\}$, where $u\notin V$ and $n=|V|$. Each peer $v$ chooses its partial view $P_v$ independently and uniformly from the $k$-subsets of the other peers. The inverted partial view of $u$ is the set of owners of views containing $u$,
\[
I(u)=\{v\in V:u\in P_v\}.
\]
For each $v\in V$, the eligible set for its view is $(V\cup\{u\})\setminus\{v\}$, of size $n$. Thus $\pr(u\in P_v)=k/n$, independently across $v$. It follows that $I(u)$ is a $k/n$ binomial subset of $V$ and $|I(u)|$ has law $\bin{n}{k/n}$.

\paragraph{Updating the overlay on a join}
Let $V$ be the set of existing peers before $u$ joins, with $1\leq k\leq n-1$. Each peer $v \in V$ starts with an independent uniform $k$-subset of $V\setminus\{v\}$, which has size $n-1$. The joining peer has access to an ideal oracle that returns independent uniform identifiers from $V$, using randomness independent of the existing views. The existing peers and their views stay fixed while the joining peer selects the recipients, and the update is applied without concurrent membership or view changes.

Using fresh randomness, $u$ can sample a $k/n$ binomial subset $B$ of $V$ by our novel sampling algorithm in Section~\ref{simulation_bin}. Each $v\in B$ receives a request to replace one uniformly chosen entry in its view with $u$. The choices of entries are independent across peers and of the sampling of $B$. Each $v\notin B$ keeps its view. The denominator is $n$ because each peer in $V$ has $n$ eligible neighbors after the join, including $u$ but excluding itself. The joining peer uses the identifiers in $B$ to address the replacement requests. A draw of $|B|$ alone would leave the recipients unspecified.

For any peer $v \in V$, conditional on $v\notin B$, its view remains a uniform $k$-subset of $V\setminus\{v\}$. Conditional on $v\in B$, deleting a uniformly chosen entry from its old view leaves a uniform $(k-1)$-subset of $V\setminus\{v\}$ by symmetry. Adding $u$ then gives a uniform view among the $k$-subsets that contain $u$. Exactly a fraction $k/n$ of all eligible post-join views contain $u$, so the two cases combine to give the uniform law on all post-join views. The input views, selection indicators, and replacement choices are independent across the peers in $V$, so their updated views remain independent. The joining peer can create its own view with a fresh uniform $k$-subset of $V$ using the sampler above. Its inverted view after the update is exactly $B$, and it sends $k$ replacement requests in expectation.

\paragraph{Exactness over successive joins}
Duchon and Duvignau~\cite{duchon2014local} maintain uniform directed graphs with fixed outdegree under local updates. Their insertion rule uses $n$ to sample a $\bin{n}{k/n}$ count, then chooses a uniform subset of that size as the recipients. \textsc{Improved-Bink} (Algorithm~\ref{algo_bink_amélioré}) for $k\geq2$ and \textsc{Sim-Duplicate-Subset} for $k=1$ supply the same recipient law from oracle draws when $n$ is unknown.

Starting with independent uniform views, we can apply the one-join argument at every step of a prescribed sequence of joins. The overlay has independent uniform views on the current peer set after each step, so two orders of inserting the same peers give the same final overlay distribution. This reduces questions about the distribution at a given step to questions about a single draw from the corresponding random graph model. With approximate updates, the analysis must also account for how the errors propagate through the sequence.

For example, a $\poisson{k}$ count can exceed $n$, while the number of recipients is bounded by $n$. Even capping the count at $n$ and selecting a uniform subset of the resulting size changes the probability that the new peer appears in no view. The Poisson rule gives $e^{-k}$ for that event, whereas independent inclusion gives $(1-k/n)^n$. Thus this substitution already changes the overlay law after one join.

\subsection{Optimal Simulation of Uniforms from the Uniform-Sampler} \label{subsec:opt_uniforms}

Let us continue by briefly describing how uniforms on $\intn{n}$ can be simulated in the opaque-set model (i.e., how to reduce the integer-drawing model to the opaque-set one); note that such sampling comes at an unavoidable drawing cost that is linear in $n$.

To generate a uniform integer, we simply call the primitive \rv{} until we retrieve the first element returned by the function, and then return the number of \textit{different} elements seen during the procedure, i.e. $\unif{\intn{n}}$ can be implemented by:
\begin{algorithmic}
\State $u \leftarrow \draw{}$
\State $D \leftarrow \{u\}$
\Repeat 
    \State $x \leftarrow$ \draw{}
    \State $D \gets D \cup \{x\}$
\Until{$x = u$}
\State \Return $|D|$
\end{algorithmic}

This simple method simulates the construction of the cycle containing a given element, the first obtained via \rv{}, in a uniform permutation of $V$. When previously encountered values, other than the first, are drawn, they are simply ignored, just as when generating the cycle of element $1$ with rejection by drawing from $\intn{n}$.
It is well-known and straightforward to verify that this size is uniformly distributed over the set $\intn{n}$: the number of permutations of size $n$ where a fixed element is contained in a cycle of size $i$ is
$$ \binom{n-1}{i-1}\cdot (i-1)! \cdot (n-i)! = (n-1)! = \frac{1}{n}\cdot n!.$$

On average, it will take $n+1$ calls to \rv{} to generate such a uniform variable over $\intn{n}$.
Moreover, any algorithm simulating the uniform distribution over $\intn{n}$ will require, on average, $\Omega(n)$ calls to \rv{}. Indeed, at least $i$ draws are necessary before being able to return $i \in \intn{n}$, since an algorithm returning $\ell > i$ after only $i$ draws is necessarily incorrect: if at most $i$ distinct values have been observed, it is possible that $n$ is equal to $i$, and $\ell$ does not belong to the support of the distribution $\unif{\intn{n}}$. Furthermore, an algorithm that draws a uniform variable over $\intn{n}$ has a probability greater than $1/2$ of returning a value of at least $n/2$, which provides the bound $\Omega(n)$ on the expectation.

The presented algorithm is therefore optimal up to a constant factor.

\subsection{Bernoulli and Geometric Distributions} \label{subsec:bernoulli}

Suppose we want a bit that is $1$ with probability $k/n$, where $1\leq k\leq n$. We can create exactly $k$ favorable labels by collecting a uniform $k$-subset as in \S~\ref{subsec:subsets}. A fresh draw hits one of those labels with probability $k/n$, so we return $1$ on a hit and $0$ otherwise. When $n=k$, the subset is all of $V$ and the draw always hits it. Collecting the subset and making the final draw takes $1+\sum_{i=0}^{k-1}n/(n-i)=k+1+\mathcal{O}(1/n)$ draws in expectation for fixed $k$. If we keep the subset and count how many fresh draws it takes to hit it, we obtain a geometric random variable with success probability $k/n$.

For $k=1$, the procedure simply asks whether two draws agree. Could we use repeated tests of this kind to obtain the bit for larger $k$? Testing each disjoint pair gives an independent bit of bias $p=1/n$. When $n>k$, a linear Bernoulli factory can turn those bits into a bit of bias $kp$, since $kp\leq 1-1/(k+1)$~\cite{huber2016nearly}.

To see what is lost when we keep just the collision bit from each pair, consider a test that uses three draws. Return $1$ if all three labels are distinct. After the first draw, the second must avoid one label, and the third must avoid both labels already seen. The success probability is therefore $(1-1/n)(1-2/n)$, as in Lemma~\ref{sequence_proba}. With two labels the test can never succeed, whereas with three it succeeds with positive probability.

Now suppose a factory could produce a bit with the same law using only the collision bits from disjoint pairs. At $n=3$ there must be a finite sequence of input bits and local fair bits on which it halts and returns $1$. Every bit in that sequence can also occur at $n=2$, since the input biases $1/3$ and $1/2$ are both strictly between $0$ and $1$. The factory would therefore sometimes return $1$ at $n=2$, where three distinct labels are impossible.

This also explains the promise $n>k$ in the linear factory for $k\geq2$. Any finite sequence that makes the factory return $0$ at $n>k$ could also occur at $n=k$, where the answer must always be $1$. The subset test works across the endpoint because it keeps the labels. Once it has collected all $k$ labels at $n=k$, a fresh draw outside the subset is impossible. In the integer-drawing model, the labels already identify a set of $k$ favorable outcomes. A single draw suffices: return $1$ if its value is at most $k$.

\section{Efficient Simulation of the \bin{$n$}{$k/n$} Distribution} \label{simulation_bin}

We now turn to exact sampling of $\bin{n}{k/n}$ and of $k/n$ binomial subsets for fixed $k$. The integer-drawing model gives a benchmark for count sampling, since each sampled integer supplies a lower bound on $n$. In the opaque-set model we use repeats among the draws. We first construct the $1/n$ sampler using permutations, then combine independent calls to the subset sampler on restricted sets using the rejection method of Section~\ref{subsec:subsets}.

\subsection{Binomial Counts in the Integer-Drawing Model} \label{opt_unif_algs}

We present an approach to simulate \( \text{Bin}(n, k/n) \) using uniform samples over \( \intn{n} \), without prior knowledge of \( n \) (but with the guarantee that \( n \geq k \)).  
Assuming access to a generator that produces a uniform integer from \( \{1, \dots, n\} \), we develop efficient probabilistic algorithms for simulating \( \text{Bin}(n, k/n) \).  
We begin with the case \( k = 1 \), which requires only a single uniform draw, before extending to \( k \geq 2 \), where the expected number of draws is \( 1 + \mathcal{O}(1/n) \).  
Their expected oracle draw counts provide a benchmark for the opaque-set algorithms below.

\begin{notation}
We denote $b_{k,n}(j)$ as the probability that a random variable distributed according to the binomial distribution with parameters $n$ and $k/n$ equals $j$, when $n \geq k \geq 1$, \ie{} $$b_{k,n}(j) = \binom{n}{j} \left( \frac{k}{n} \right)^j \left( 1 - \frac{k}{n} \right)^{n-j}$$ for $0 \leq j \leq n$ and $b_{k,n}(j) = 0$ for $j > n$.
\end{notation}

\subsubsection{Case $k = 1$} 

We propose the following two-step procedure to simulate $\bin{n}{1/n}$:

\begin{algorithm}
\caption{\textsc{Bin1}}
\label{algo_bin1}
\begin{enumerate}
\item Generate $m$ as a uniform variable over $\intn{n}$.
\item If $m=1$, return $1$. Otherwise return $0\leq j\leq m$ with probability $p_m(j)=m b_{1,m}(j)-(m-1)b_{1,m-1}(j)$.
\end{enumerate}
\end{algorithm}

The following lemma ensures that $p_m(j) \geq 0$.

\begin{lemma}\label{binomial_lemma}
For $n\geq 2$ and $0\leq j\leq n$, we have $n b_{1,n}(j)\geq(n-1)b_{1,n-1}(j)$.
\end{lemma}

\begin{proof}
The inequality holds directly at $n=2$ and at $j=n$. For $n\geq 3$, write $f(x)=(1-1/x)^x$ for $x>1$. Its derivative is
\[
f'(x)=f(x)\left(\log\frac{x-1}{x}+\frac{1}{x-1}\right)>0,
\]
since $\log(1+y)<y$ for $y=1/(x-1)>0$. Thus $n b_{1,n}(0)=n f(n)\geq(n-1)f(n-1)$. For $j=1$, use $n b_{1,n}(1)=n^2 f(n)/(n-1)$ and $n^2(n-2)\geq(n-1)^3$ for $n\geq 3$. This gives $n b_{1,n}(1)\geq(n-1)b_{1,n-1}(1)$. For $1\leq j\leq n-2$, the ratios of consecutive masses satisfy
\[
\frac{b_{1,n}(j+1)/b_{1,n}(j)}{b_{1,n-1}(j+1)/b_{1,n-1}(j)}
=\frac{(n-2)(n-j)}{(n-1)(n-1-j)}\geq 1.
\]
The desired inequality propagates from $j=1$ through $j=n-1$.
\end{proof}

\begin{proposition}\label{proposition_bin1}
The procedure \textsc{Bin1} returns $j$ with probability $b_{1,n}(j)$.
\end{proposition}

\begin{proof}
For $m\geq 2$, Lemma~\ref{binomial_lemma} gives nonnegative probabilities, and summing over $j$ gives $m-(m-1)=1$. At $m=1$, the returned law is $b_{1,1}$. Averaging over the first uniform draw, the differences telescope:
\[
\frac1n\left(b_{1,1}(j)+\sum_{m=2}^n[m b_{1,m}(j)-(m-1)b_{1,m-1}(j)]\right)=b_{1,n}(j).
\]
\end{proof}

\subsubsection{Case $k \geq 2$}\label{subsubsec:bin-k}

For $k\geq 2$, a single uniform draw from $\intn{n}$ cannot suffice for all $n\geq k$. At $n=k$ the count is always $k$, so the algorithm must return $k$ whenever the draw is at most $k$. At $n=k+1$ this forces probability at least $k/(k+1)$ for output $k$, whereas $b_{k,k+1}(k)=(k/(k+1))^k<1/2$. This last inequality follows from $(1+1/k)^k>2$ by the binomial theorem.

The obstruction also applies to one uniform draw from $\inter{k}{n}$, the law of a draw from $\intn{n}$ conditioned to be at least $k$. At $n=k$ the draw is $k$ and the algorithm must return $k$. At $n=k+1$ this forces probability at least $1/2$ for output $k$.

\begin{lemma}\label{lemma:pjkm}
For $k\geq 1$, $n\geq k+2$, and $0\leq j\leq n$, we have
\[
(n-k+1)b_{k,n}(j)\geq(n-k)b_{k,n-1}(j).
\]
\end{lemma}

\begin{proof}
For $j=n$ the right-hand side is zero. For $0\leq j<n$, let $A(j)=(n-k+1)b_{k,n}(j)/((n-k)b_{k,n-1}(j))$. Direct substitution gives
\[
\frac{A(j+1)}{A(j)}=\frac{n-j}{n-j-1}\frac{n-k-1}{n-k}
\qquad (0\leq j\leq n-2).
\]
The ratio is below $1$ for $j<k$, equals $1$ at $j=k$, and is above $1$ for $j>k$. Hence it suffices to show $A(k)\geq 1$. Writing $h=n-k\geq 2$ gives
\[
A(k)=\left(1+\frac1h\right)
\left(1+\frac1{h-1}\right)^{h-1}
\left(1+\frac1{n-1}\right)^{-(n-1)}.
\]
The last factor is at least $e^{-1}$ by $\log(1+x)\leq x$. For the first two factors, $\log(1+x)\geq 2x/(2+x)$ for $x\geq 0$, as is seen by differentiating the difference. Their logarithms sum to at least
\[
\frac{2}{2h+1}+\frac{2(h-1)}{2h-1}
=1+\frac{2}{2h+1}-\frac{1}{2h-1}\geq 1.
\]
Thus $A(k)\geq 1$.
\end{proof}

With the additional promise $n\geq k+1$, one draw $m$ from $\inter{k}{n}$ suffices if the first two possible draw values are handled together. Applying the difference formula at $m=k+1$ would give $2b_{k,k+1}(k)-b_{k,k}(k)<0$, and $m=k+1$ remains possible even for $n\geq k+2$. Instead, for either $m=k$ or $m=k+1$, sample from $b_{k,k+1}$. For $m\geq k+2$, use $p_{k,m}(j)=(m-k+1)b_{k,m}(j)-(m-k)b_{k,m-1}(j)$. These probabilities are nonnegative by Lemma~\ref{lemma:pjkm} and sum to $1$. The unconditional mass at $j$ is
\[
\frac{2 b_{k,k+1}(j)+\sum_{m=k+2}^{n}p_{k,m}(j)}{n-k+1}
=b_{k,n}(j),
\]
by telescoping. The promise $n\geq k+1$ ensures that both boundary draw values are available. With the integer oracle on $\intn{n}$, rejection sampling supplies this one restricted draw using $n/(n-k+1)$ oracle draws in expectation.

For the full range $n\geq k$, Algorithm~\ref{algo:bin-k} uses at most two draws from $\inter{k}{n}$. Define $\alpha_m=(m-k+1)^2/(m-k+2)$ for $m\geq k$.

\begin{algorithm}
\caption{\textsc{Bin-k}}
\label{algo:bin-k}
\begin{enumerate}
\item Draw $m$ uniformly from $\inter{k}{n}$. If $m=k$, replace it with a second independent uniform draw from $\inter{k}{n}$.
\item If the final $m$ is $k$, return $k$. Otherwise, for $0\leq j\leq m$ with $j\neq k$, return $j$ with probability $p_{k,m}(j)=\alpha_m b_{k,m}(j)-\alpha_{m-1}b_{k,m-1}(j)$. Return $k$ with the complementary probability.
\end{enumerate}
\end{algorithm}

The final value of $m$ has probability $\ell_{k,n}(m)=1/(n-k+1)^2$ at $m=k$, and probability $\ell_{k,n}(m)=(n-k+2)/(n-k+1)^2=1/\alpha_n$ for each $m>k$. The former event requires both draws to equal $k$. In the latter case the value can come from either the initial draw or the redraw.

\begin{proposition}
\textsc{Bin-k} returns $j$ with probability $b_{k,n}(j)$ for every $n\geq k$.
\end{proposition}

\begin{proof}
For $m\geq k+2$, Lemma~\ref{lemma:pjkm} gives $\alpha_m b_{k,m}(j)\geq\alpha_{m-1}b_{k,m-1}(j)$ for every $j$, because
\[
\frac{\alpha_m}{\alpha_{m-1}}\geq\frac{m-k+1}{m-k},
\]
by $(m-k+1)^2\geq(m-k)(m-k+2)$. In particular, the probabilities for $j\neq k$ are nonnegative. At $m=k+1$ they are nonnegative because $b_{k,k}(j)=0$ for $j\neq k$. The complementary probability at $k$ is
\[
p_{k,m}(k)=1-\alpha_m+\alpha_{m-1}
+\alpha_m b_{k,m}(k)-\alpha_{m-1}b_{k,m-1}(k).
\]
For $m\geq k+2$ this is nonnegative by the same inequality and $1-\alpha_m+\alpha_{m-1}=1/[(m-k+1)(m-k+2)]$. At $m=k+1$ it equals $(4 b_{k,k+1}(k)-1)/3>0$, since $(1+1/k)^k<e$. The case $m=k$ is the deterministic return.

For $j\neq k$ the term at $m=k$ vanishes because that branch returns $k$. The remaining terms all have the same weight $1/\alpha_n$ at true size $n$. Therefore, for $n>k$ and $j\neq k$, the unconditional output mass is
\[
\frac{1}{\alpha_n}\sum_{m=k+1}^{n}
\bigl(\alpha_m b_{k,m}(j)-\alpha_{m-1}b_{k,m-1}(j)\bigr)
=b_{k,n}(j),
\]
using $b_{k,k}(j)=0$. At $n=k$ the algorithm returns $k$ almost surely, and for $n>k$ the mass at $k$ follows by normalization.
\end{proof}

\begin{remark}
\textsc{Bin-k} requests one uniform integer in $\inter{k}{n}$ and requests a second with probability $1/(n-k+1)$. With an integer-drawing oracle on $\intn{n}$, each such request uses rejection sampling and has expected cost $n/(n-k+1)$. The expected number of oracle draws is therefore
\[
\frac{n}{n-k+1}\left(1+\frac{1}{n-k+1}\right)
=\frac{n(n-k+2)}{(n-k+1)^2}
=1+\mathcal{O}(1/n)
\]
for fixed $k$ as $n\to\infty$. The formula applies also at $n=k$, where it gives $2k$ oracle draws in expectation for the procedure as written. Local random bits used to sample the returned count are excluded.
\end{remark}

\subsection{The First Duplicate Algorithm}
\label{algo_premier_doublon_sec}

In the opaque-set model, each uniform integer in $\intn{n}$ supplied by the routine in \S~\ref{subsec:opt_uniforms} costs $n+1$ draws in expectation. Composing that routine with the integer-drawing algorithms gives an expected cost of $n+1$ for \textsc{Bin1} and $(n+1)n(n-k+2)/(n-k+1)^2=n+\mathcal{O}(1)$ for \textsc{Bin-k} with fixed $k$. This is prohibitive if $n$ is large and \draw{} is an expensive primitive to call.

However, it is possible to improve this complexity and achieve a sublinear cost. In this section, we present a novel algorithm that simulates the law $\bin{n}{1/n}$, called the ``first duplicate algorithm'', which requires on average $\bigo(\sqrt{n})$ calls to a uniform generator over $V$ with $|V|= n$. Here, a \textit{duplicate} refers to an element that is obtained a second time by the generator.

As with our previous procedures, the algorithm consists of two steps, where the draws from $V$ only occur in the resolution of the first step.

\begin{algorithm}
\caption{\textsc{First-Duplicate-Algorithm}}
\label{algo_premier_doublon}
\begin{enumerate}
\item Draw uniformly from $V$ until one of the elements is drawn a second time.
\item Return the number of fixed points of a uniform random permutation of the distinct labels drawn before the repeat.
\end{enumerate}
\end{algorithm}

\begin{theorem} \label{theorem:algo2}
For all $j \in \inter{0}{n}$, the first duplicate algorithm returns $j$ with probability $b_{1,n}(j)$.
\end{theorem}

\begin{proof}
Let $X_1,X_2,\ldots$ be the independent uniform draws from $V$, and let $T$ be the index of the first draw that repeats a previous label. Put $M=T-1$ and $S=\{X_1,\ldots,X_M\}$. Thus $M$ is the number of distinct labels and the size of the permutation, while the first step makes $T=M+1$ calls to \draw{}. For $0\leq m\leq n$,
\begin{equation}\label{eq:first-duplicate-tail}
\pr(M\geq m)=\pr(T>m)=\frac{(n)_m}{n^m}.
\end{equation}
This is the probability that the first $m$ draws are all distinct. For $1\leq m\leq n$, a repeat on draw $m+1$ then has conditional probability $m/n$, so $\pr(M=m)=((n)_m/n^m)(m/n)$.

Conditional on $M=m$, the set $S$ is a uniform $m$-subset of $V$ by symmetry. Given $S$, the permutation of its labels is uniform. Let $U\subseteq V$ have size $r$. For $m\geq r$, the probability that every element of $U$ is fixed is given by the probability of $U\subseteq S$ times the probability of fixing every element of $U$ in a uniform permutation of $S$. Conditional on $M=m$, this product is
\[
\frac{\binom{n-r}{m-r}}{\binom{n}{m}}\frac{(m-r)!}{m!}
=\frac{1}{(n)_r}.
\]
For $m<r$, the event is impossible. Averaging over $M$ and using \eqref{eq:first-duplicate-tail} gives probability $(n)_r/(n^r(n)_r)=n^{-r}$ for every $U$. These joint inclusion probabilities give mutually independent Bernoulli indicators with parameter $1/n$, so the number of fixed points has law $\bin{n}{1/n}$.
\end{proof}

If instead of returning the number of fixed points of the generated permutation, we return the set of these fixed points, we then obtain a \textit{binomial subset} of probability $1/|V|$ of $V$, an advantage that we shall exploit later.


The first step makes $T$ draws, including the repeat, and the second uses local randomness. Summing \eqref{eq:first-duplicate-tail} gives the expected number of draws
\[
\mathbb{E}[T]=\sum_{m=0}^n\frac{(n)_m}{n^m}
=\sqrt{\frac{\pi n}{2}}+\frac{2}{3}+\bigo(n^{-1/2}),
\]
where the asymptotic expansion is the classical birthday estimate~\cite{knuth_acp3,flajolet1995ramanujan}.

\begin{figure}[t]
  \centering
  \begin{minipage}[t]{.345\linewidth}
    \vspace{0pt}
    \setlength{\intextsep}{0pt}
\begin{algorithm}[H]
\caption{\textsc{Sim-Duplicate}}
\label{algo_doublonbinn1n}
\footnotesize
\algrenewcommand\algorithmicindent{.85em}
\algtext*{EndIf}
\begin{algorithmic}[1]
\Statex $\triangleright$ \parbox[t]{\dimexpr\linewidth-1em\relax}{\raggedright
  $m$ is the permutation size, $j$ counts its fixed points, $g$ is the largest non-fixed point ($0$ for the identity).}
\State $m \gets 1, \, g \gets 0, \, j \gets 1$
\State $S \leftarrow$ $\{$ \uniform{}  $\}$
\Loop
	\State $i \gets \textit{Random}(m+1)$ \label{doublon_begin}
	\If{$i=m+1$} 
		\State $j \gets j+1$ 
	\ElsIf{$i>g$} 
		\State $j \gets j-1, g \gets m+1$ 
	\Else \State \Return $j$  \label{doublon_end}
	\EndIf
	\State $x \leftarrow $ \uniform{} \label{doublon_uniform} 
	\If{$x \in S$} \label{doublon_inv1}
	 	\If{$g=m+1$}
	 		\State \Return $j+1$
	 	\Else
	 		\State \Return $j-1$ \label{doublon_inv2}
	 	\EndIf 
	\Else
		\State $S \leftarrow S \cup \{x\}$
	\EndIf
	\State $m \gets m+1$
\EndLoop
\end{algorithmic}
\end{algorithm}
  \end{minipage}\hfill
  \begin{minipage}[t]{.635\linewidth}
    \vspace{0pt}
    \centering
    \inlinefigure{\linewidth}{4pt}{%
\definecolor{ink}{HTML}{1E2933}
\definecolor{muted}{HTML}{475764}
\definecolor{drawband}{HTML}{F1F7F9}
\definecolor{randband}{HTML}{FDF7EB}
\definecolor{drawink}{HTML}{185467}
\definecolor{randink}{HTML}{714812}
\definecolor{lineink}{HTML}{758590}
\definecolor{returnink}{HTML}{245744}

\pgfdeclarelayer{bands}
\pgfdeclarelayer{edges}
\pgfsetlayers{bands,edges,main}

\newcommand{\ddtreetreelabelfont}{\fontsize{10.5}{12}\selectfont}
\newcommand{\ddtreetreenotefont}{\fontsize{9.5}{11}\selectfont}
\newcommand{\ddtreepermutation}[1]{\texttt{#1}}
\newcommand{\ddtreestate}[2]{\(j=#1,\ g=#2\)}
\newcommand{\ddtreestackedstate}[2]{\(j=#1\)\\\(g=#2\)}

\begin{tikzpicture}[
    font=\sffamily\ddtreetreelabelfont,
    text=ink,
    choice/.style={draw=lineink, fill=white, rounded corners=2pt,
                   line width=.55pt, minimum height=9mm, inner xsep=3pt,
                   align=center},
    terminal/.style={choice, draw=returnink, line width=.8pt},
    edge/.style={-{Latex[length=1.6mm]}, draw=lineink, line width=.65pt},
    index/.style={fill=white,inner xsep=2pt,inner ysep=1pt,
                  text=randink,font=\sffamily\ddtreetreenotefont},
    next/.style={edge, densely dashed}
]
  \node[anchor=north,font=\sffamily\bfseries\Large] at (9.06,-1.03)
    {Alternating oracle draws and DD-tree choices};

  \begin{pgfonlayer}{bands}
    \foreach \y/\bandcolor in {-3.05/drawband,-5.90/randband,-8.75/drawband,
                            -11.60/randband,-14.45/drawband}
      \fill[\bandcolor,rounded corners=3pt] (0,{\y+1.13}) rectangle (18.12,{\y-.80});
    \fill[randband,rounded corners=3pt] (0,-16.13) rectangle (18.12,-18.34);
  \end{pgfonlayer}

  \foreach \y/\bandcolor/\labelcolor/\steplabel in {
    -3.05/drawband/drawink/{Draw \(X_1\)},
    -5.90/randband/randink/{Choose \(i\)},
    -8.75/drawband/drawink/{Draw \(X_2\)},
    -11.60/randband/randink/{Choose \(i\)},
    -14.45/drawband/drawink/{Draw \(X_3\)},
    -17.30/randband/randink/{Choose \(i\)}}
    \node[anchor=west,fill=\bandcolor,inner sep=2pt,text=\labelcolor,
          font=\sffamily\ddtreetreelabelfont\bfseries] at (.21,{\y+.89}) {\steplabel};

  \node[choice] (first) at (7.60,-3.05)
    {\(A\)\\\ddtreepermutation{1}\\\ddtreestate{1}{0}};
  \node[anchor=east,draw=lineink,fill=white,rounded corners=2pt,line width=.45pt,
        inner sep=4pt,text width=5.65cm,align=left,text=muted,
        font=\sffamily\ddtreetreenotefont] at (17.88,-2.89)
    {Name new labels \(A,B,C\) in order.\\
     After \(m\) distinct draws, choose a child \(i\)
     uniformly from \(\{1,\ldots,m+1\}\).};

  \node[choice] (pair) at (4.0,-5.90) {\ddtreepermutation{21}\\\ddtreestate{0}{2}};
  \node[choice] (identitytwo) at (12.95,-5.90) {\ddtreepermutation{12}\\\ddtreestate{2}{0}};

  \node[terminal] (repeatleft) at (2.08,-8.75) {Repeat \(A\)\\\textbf{Return \(1\)}};
  \node[choice] (newleft) at (4.65,-8.75) {New \(B\)};
  \node[terminal] (repeatright) at (10.2,-8.75) {Repeat \(A\)\\\textbf{Return \(1\)}};
  \node[choice] (newright) at (13.3,-8.75) {New \(B\)};

  \node[terminal] (zero) at (2.11,-11.60)
    {\ddtreepermutation{312, 231}\\\textbf{Return \(0\)}};
  \node[choice] (pairwiththree) at (4.5,-11.60) {\ddtreepermutation{213}\\\ddtreestate{1}{2}};
  \node[choice] (pairwithone) at (8.25,-11.60) {\ddtreepermutation{321}\\\ddtreestate{1}{3}};
  \node[choice] (pairwithtwo) at (11.6,-11.60) {\ddtreepermutation{132}\\\ddtreestate{1}{3}};
  \node[choice] (identitythree) at (15.55,-11.60) {\ddtreepermutation{123}\\\ddtreestate{3}{0}};

  \node[terminal] (rthreea) at (2.68,-14.45) {\(A\) or \(B\)\\\textbf{Return \(1\)}};
  \node[choice] (nthreea) at (4.32,-14.45) {New \(C\)};
  \node[terminal] (rthreeb) at (6.70,-14.45) {\(A\) or \(B\)\\\textbf{Return \(1\)}};
  \node[choice] (nthreeb) at (8.34,-14.45) {New \(C\)};
  \node[terminal] (rthreec) at (10.55,-14.45) {\(A\) or \(B\)\\\textbf{Return \(1\)}};
  \node[choice] (nthreec) at (12.19,-14.45) {New \(C\)};
  \node[terminal] (rthreed) at (14.55,-14.45) {\(A\) or \(B\)\\\textbf{Return \(3\)}};
  \node[choice] (nthreed) at (16.19,-14.45) {New \(C\)};

  \node[terminal] (ra) at (1.55,-17.30)
    {\ddtreepermutation{4132,2431}\\\textbf{Return \(1\)}};
  \node[choice] (aa) at (3.24,-17.30) {\ddtreepermutation{2143}\\\ddtreestackedstate{0}{4}};
  \node[choice] (ab) at (4.74,-17.30) {\ddtreepermutation{2134}\\\ddtreestackedstate{2}{2}};
  \node[terminal] (rb) at (6.57,-17.30)
    {\ddtreepermutation{4213,2314}\\\ddtreepermutation{3241}\\\textbf{Return \(1\)}};
  \node[choice] (b) at (8.39,-17.30) {\ddtreepermutation{3214}\\\ddtreestackedstate{2}{3}};
  \node[terminal] (rc) at (10.22,-17.30)
    {\ddtreepermutation{3124,1423}\\\ddtreepermutation{1342}\\\textbf{Return \(1\)}};
  \node[choice] (c) at (12.04,-17.30) {\ddtreepermutation{1324}\\\ddtreestackedstate{2}{3}};
  \node[choice] (da) at (14.16,-17.30)
    {\ddtreepermutation{4231,1432}\\\ddtreepermutation{1243}\\\ddtreestate{2}{4}};
  \node[choice] (db) at (16.21,-17.30) {\ddtreepermutation{1234}\\\ddtreestackedstate{4}{0}};

  \begin{pgfonlayer}{edges}
    \foreach \parent/\child in {
      pair/repeatleft,pair/newleft,identitytwo/repeatright,identitytwo/newright,
      pairwiththree/rthreea,pairwiththree/nthreea,
      pairwithone/rthreeb,pairwithone/nthreeb,
      pairwithtwo/rthreec,pairwithtwo/nthreec,
      identitythree/rthreed,identitythree/nthreed}
      \draw[edge] (\parent.south) -- (\child.north);
    \foreach \parent/\child/\idx/\at in {
      first/pair/{i=1}/.56,first/identitytwo/{i=2}/.56,
      newleft/zero/{i\in\{1,2\}}/.66,newleft/pairwiththree/{i=3}/.66,
      newright/pairwithone/{i=1}/.60,newright/pairwithtwo/{i=2}/.60,
      newright/identitythree/{i=3}/.60,
      nthreea/aa/{i=3}/.72,nthreea/ab/{i=4}/.72,
      nthreeb/b/{i=4}/.74,nthreec/c/{i=4}/.74,nthreed/db/{i=4}/.74}
      \draw[edge] (\parent.south) -- node[index,pos=\at] {\(\idx\)} (\child.north);
    \draw[edge] (nthreea.south) --
      node[index,pos=.49,above left,inner sep=1pt] {\(i\in\{1,2\}\)} (ra.north);
    \foreach \parent/\child in {nthreeb/rb,nthreec/rc,nthreed/da}
      \draw[edge] (\parent.south) --
        node[index,pos=.49,above left,inner sep=1pt] {\(i\in\{1,2,3\}\)} (\child.north);
    \foreach \child in {aa,ab,b,c,da,db}
      \draw[next] (\child.south) -- (\child.south |- 0,-18.95);
  \end{pgfonlayer}

  \node[text=drawink,font=\sffamily\small\bfseries]
    at (9.06,-19.31) {Continuing branches next draw \(X_4\).};
\end{tikzpicture}%
}
  \end{minipage}
  \caption{\textsc{Sim-Duplicate} and the first six levels of the alternation tree. Permutations are
    shown in one-line notation. A non-special child settles the count before
    the next oracle draw. After a special child is chosen, a repeat returns
    the parent's fixed-point count, and a new label advances to the child.}
  \label{fig:dd-tree-alternation}
\end{figure}

\subsection{Improved First-Duplicate Algorithm} \label{subsec:improved-duplicate}

The first-duplicate algorithm waits for a repeat to find out how large a permutation it needs. We can start generating the permutation as the labels arrive, using the combinatorial construction of Duchon and Duvignau~\cite{duchon2014new,duchon2016preserving}, which we call the DD-tree (cf. the ``Choose $i$'' levels in Figure~\ref{fig:dd-tree-alternation}).

A generation tree arranges permutations by size. The empty permutation is at the root, and a permutation of size $m$ has $m+1$ children of size $m+1$. Every permutation appears once, so choosing a uniform child at each step gives a uniform permutation at each level. The DD-tree has a further property that matters here. Once the descent reaches a \emph{non-special} permutation, every descendant has the same number of fixed points. We can read off that number without generating the rest of the permutation.

This property already gives a Poisson sampler~\cite{duchon2014new}. Using local randomness alone, descend the tree until the first non-special permutation and return its number of fixed points. The descent almost surely reaches such a permutation, and the fixed-point count of a uniform permutation converges to $\poisson{1}$ as its size grows. The count at which the descent settles therefore has exactly that law. Summing $k$ independent runs gives a $\poisson{k}$ draw using only local randomness.

For the first-duplicate problem, the count we want is the one at level $M$, the number of distinct labels before the first repeat. \textsc{Sim-Duplicate} follows the tree and the draw sequence together, as shown in Figure~\ref{fig:dd-tree-alternation}. At each step it looks at the next child before asking for another label. If the count has settled, it can return immediately. If a repeat comes first, it returns the count for the $M$ distinct labels already seen. This coupling gives the exact $\bin{n}{1/n}$ law while keeping the expected number of oracle draws bounded. In Algorithm~\ref{algo_doublonbinn1n}, the primitive $\textit{Random}(q)$ selects a uniform integer from $\{1,\ldots,q\}$ using local randomness.

\begin{proposition}\label{proposition_permier_doublon_amélioré}
\textsc{Sim-Duplicate} returns $j$ with probability $b_{1,n}(j)$ for $0\leq j\leq n$, where $n=|V|$.
\end{proposition}

\begin{proof}
Couple the algorithm to an independent uniform draw sequence $(X_t)_{t\geq 1}$ and a random path $(\sigma_m)_{m\geq 1}$ down the DD-tree. The path starts at the singleton permutation and selects each child uniformly. Every $\sigma_m$ is uniform over the permutations of size $m$, since each node at size $m$ has $m+1$ children and each child has a unique parent. Conditional on $M=T-1$ and on the observed labels before the repeat, relabeling $\sigma_M$ by those distinct labels therefore gives the permutation used in Theorem~\ref{theorem:algo2}.

In the DD-tree, every descendant of a non-special permutation is non-special and has the same number of fixed points. For a special parent of size $m$, child $m+1$ is special and adds a fixed point, leaving $g$ unchanged. Each child indexed by $g<i\leq m$ is special and loses one fixed point, with $m+1$ becoming its largest non-fixed point. The children with $i\leq g$ are non-special and preserve the parent's count. These rules give the updates to $j$ and $g$ in Algorithm~\ref{algo_doublonbinn1n}.

In iteration $m$, the algorithm inspects $\sigma_{m+1}$ from the special parent $\sigma_m$. If the child is non-special, it returns the parent's count at line~\ref{doublon_end}. At that point $M\geq m$, so this is also the count of $\sigma_M$, whether $M=m$ or $\sigma_M$ descends from the chosen child. If the child is special, the algorithm draws $X_{m+1}$. On a repeat, $M=m$, and the return branches at lines~\ref{doublon_inv1}--\ref{doublon_inv2} undo the change in the fixed-point count. On a new label, the algorithm continues with the special child and $m+1$ distinct labels. Thus it always returns the count of $\sigma_M$ and uses at most $T$ draws. Theorem~\ref{theorem:algo2} gives the output law.
\end{proof}

\begin{proposition}\label{cost_premier_doublon}
For every $n\geq 1$, the expected number of draws from $V$ made by \textsc{Sim-Duplicate} is
\begin{equation}\label{eq:sim-duplicate-draws}
d(n)=1+\sum_{m=1}^n \frac{(n)_m}{n^m}\frac{2^m}{(m+1)!}
<\frac{e^2-1}{2}<3.2.
\end{equation}
\end{proposition}

\begin{proof}
Let $C$ be the number of draws actually made by \textsc{Sim-Duplicate}. The initial draw always occurs. For $1\leq m\leq n$, the event $C>m$ occurs exactly when the first $m$ draws are distinct and $\sigma_{m+1}$ is special. A special child has special ancestors, so under these conditions the algorithm reaches iteration $m$ and makes draw $m+1$, even if that draw is a repeat. The two conditions are independent. There are $2^m$ special permutations at size $m+1$, one for each choice of a fixed-point set whose complement has even size: on that complement the special permutation pairs consecutive labels in increasing order~\cite{duchon2014new}. Hence
\[
\pr(C>m)=\frac{(n)_m}{n^m}\frac{2^m}{(m+1)!}.
\]
Since $C\leq n+1$, summing the tail and bounding each $(n)_m/n^m$ by $1$ gives
\[
\mathbb{E}[C]=1+\sum_{m=1}^n\pr(C>m)
<1+\sum_{m=1}^{\infty}\frac{2^m}{(m+1)!}
=\frac{e^2-1}{2}.
\]
At $n=1$, the formula gives exactly two draws. For each fixed $m$, $(n)_m/n^m$ tends to $1$, so by the summable bound the expected number of draws tends to $(e^2-1)/2$ as $n$ tends to infinity. These counts include only calls to \draw{}.
\end{proof}

Define \textsc{Sim-Duplicate-Subset} by running Algorithm~\ref{algo_doublonbinn1n} and retaining the distinct labels in order of first appearance. If the count sampler returns $j$, return the set of the first $j$ retained labels, with the empty set for $j=0$. On either return branch in iteration $m$, the count is that of the parent permutation of size $m$, so $j\leq m$ and the required labels have all been observed.

\begin{proposition}\label{prop:sim-duplicate-subset}
\textsc{Sim-Duplicate-Subset} returns a $1/n$ binomial subset of $V$ and makes the same draws as \textsc{Sim-Duplicate}.
\end{proposition}

\begin{proof}
Fix the local random choices. The algorithm uses label identities only to test whether a draw has already appeared. Its stopping decision and returned count $J$ therefore depend only on the equality pattern of the draws and the local random choices. Applying any bijection of $V$ to the draws keeps the count and stopping decision fixed and applies that bijection to the ordered list of retained labels. Since uniform draws are invariant under every such bijection, conditional on $J=j$ with positive probability, the first $j$ distinct labels form a uniform $j$-subset of $V$.

Let $B$ be the returned set. For any $A\subseteq V$ of size $j$, Proposition~\ref{proposition_permier_doublon_amélioré} gives
\[
\pr(B=A)=\frac{\pr(J=j)}{\binom{n}{j}}
=\left(\frac1n\right)^j\left(1-\frac1n\right)^{n-j}.
\]
This is the joint law of independent inclusion with probability $1/n$. Retaining and returning the labels requires no additional calls to \draw{}.
\end{proof}

\subsection{Extension to the case \texorpdfstring{$k \geq 2$}{k ≥ 2}} \label{subsec:binomial-extension}

We now use the subset routine to construct a $k/n$ binomial subset of $V$, where $k$ is fixed and $n\geq k$.

We propose to construct a binomial subset $U_i$ with probability $i/n$ from a binomial subset $U_{i-1}$ with probability $(i-1)/n$ of $V$, a subset $W \subseteq V$ of size $i-1$, and an element $u\in V\setminus W$, using Algorithm~\ref{algo:subset-extension}.

\begin{algorithm}
\caption{\textsc{$\mathcal{P}_i(U_{i-1}, W, u)$}}
\label{algo:subset-extension}
\begin{enumerate}
\item Run \textsc{Sim-Duplicate-Subset} to obtain $U$, using fresh calls to $\rva{}(V\setminus W)$ as its draws.
\item Add each element of $W$ to $U$ with probability $1/(n-(i-1))$ using fresh independent trials.
\item The subset $U_i$ is then obtained by taking the union of $U_{i-1}$ and $U$.
\end{enumerate} 
\end{algorithm}

The second step is resolved by calling $\rva{}(V \setminus W)$ and testing if we have obtained $u$. The generator $\rva{}(V \setminus W)$ itself is simulated as 
described in~\S~\ref{subsec:subsets}.

\begin{proposition}
The described procedure constructs a binomial subset $U_i$ with probability $i/n$ of $V$.
\end{proposition}

\begin{proof}
Let $x \in V$. By hypothesis, we have $x \in U_{i-1}$ with probability $(i-1)/n$.

Conditional on the inputs $U_{i-1}$, $W$, and $u$, the restricted draws and local choices are fresh. Proposition~\ref{prop:sim-duplicate-subset} gives a binomial subset of $V\setminus W$ with inclusion probability $1/(n-(i-1))$. The trials in step $2$ assign the same inclusion probability independently to the labels of $W$. Therefore the conditional law of $U$ is the $1/(n-(i-1))$ binomial subset law on $V$ for every input, which gives independence from $U_{i-1}$.

Since the subset $U$ is independent of $U_{i-1}$, we obtain:
\begin{align*}
\pr(x \in U_i) &= \pr(x \in U) + \pr(x \in U_{i-1}) - \pr(x \in U, x \in U_{i-1}) \\
&= \frac{1}{n-(i-1)} + \frac{i-1}{n} - \frac{i-1}{n(n-(i-1))} = \frac{i}{n}
\end{align*}
To achieve independence of the events $\{x \in U_i\}_{x\in V}$, it suffices to consider that the binomial set $U$ (respectively $U_{i-1}$) is constructed from $n$ i.i.d. Bernoulli random variables $(B_x)_{x\in V}$ with parameter $1/(n-(i-1))$ indicating if $x \in U$, respectively $(B'_x)_{x\in V}$ with parameter $(i-1)/n$ indicating if $x \in U_{i-1}$. For each $x$, the inclusion indicator in $U_i$ is a function only of $(B_x,B'_x)$. These pairs are independent across $x$.

\end{proof}

Given $W$ and $u$, procedure $\mathcal{P}_i$ uses $d(n-i+1)$ restricted draws in expectation for step $1$ and $i-1$ more for step $2$. Each costs $n/(n-i+1)$ oracle draws in expectation. Including the initial collection of $k$ distinct labels, iterating the procedure costs
\[
\sum_{i=1}^k \frac{n}{n-i+1}\bigl(d(n-i+1)+i\bigr).
\]
For fixed $k$, this tends to $k(e^2+k)/2$ as $n\to\infty$ by Proposition~\ref{cost_premier_doublon}. The following construction combines the inclusion trials for the excluded labels and reduces the leading cost to a term linear in $k$.

\begin{algorithm}
\caption{\textsc{Improved-Bink}}
\label{algo_bink_amélioré}
\begin{enumerate}
\item Identify $k$ distinct elements $(u_i)_{i \in \intn{k}}$ from $V$.
\item For each $i\in\intn{k}$, obtain $U^i$ by running \textsc{Sim-Duplicate-Subset} with fresh draws from $V\setminus\{u_1,\ldots,u_{i-1}\}$.
\item Calculate $U = \bigcup_{i \in \intn{k}} U^i$.
\item For each $i\in\intn{k-1}$, add $u_i$ to $U$ with probability $(k-i)/(n-i)$ using a fresh independent trial.
\item Return $U$.
\end{enumerate}
\end{algorithm}

The first step is resolved by successive calls to \draw{} as described in \S~\ref{subsec:subsets}. Step $4$ is based on simulating independent \bernoulli{$\frac{k-i}{n-i}$} random variables, where each of them is simulated by drawing a uniform element $v$ from $V \setminus \{u_1, \dots, u_i\}$, and then checking if $v \in \{u_{i+1}, \dots, u_k\}$; cf.\S~\ref{subsec:bernoulli}.

\begin{proposition}\label{prop:improved-bink}
For $2\leq k\leq n$, \textsc{Improved-Bink} returns a $k/n$ binomial subset of $V$. Its expected number of oracle draws is
\begin{equation}\label{eq:improved-bink-draws}
\sum_{i=0}^{k-1}\frac{n}{n-i}\bigl(2+d(n-i)\bigr)-1
< \frac{e^2+3}{2}\,n(H_n-H_{n-k})-1,
\end{equation}
where $d$ is given by \eqref{eq:sim-duplicate-draws} and $H_0=0$. For fixed $k$, the upper bound is $(e^2+3)k/2-1+\mathcal{O}(1/n)$ as $n\to\infty$. Local random bits are excluded.
\end{proposition}

\begin{proof}
Condition on the distinct labels $(u_1,\ldots,u_k)$ obtained in step $1$ and write $V_i=V\setminus\{u_1,\ldots,u_{i-1}\}$. The collection phase ends at a finite stopping time of the oracle draw sequence. Its unused draws are independent uniform draws on $V$, even conditional on the full history through that time. Indeed, conditional on any finite history at which the phase ends, the subsequent draws have the original independent law. The same argument applies after each later invocation, including its local random choices in the history. Consequently, conditional on the initial tuple, each invocation uses fresh draws, and rejection sampling produces independent uniform draws from its fixed $V_i$. The local choices in each invocation are also fresh. Proposition~\ref{prop:sim-duplicate-subset} therefore gives conditionally independent subsets $U^i$, each with independent inclusion probability $1/(n-i+1)$ on $V_i$. The trials in step $4$ also use fresh draws and are independent of these subsets conditional on the tuple.

If $v\notin\{u_1,\ldots,u_{k-1}\}$, it belongs to all $V_i$, so its conditional probability of being absent from the returned set is
\[
\prod_{i=1}^{k}\left(1-\frac{1}{n-i+1}\right)=\frac{n-k}{n}.
\]
If $v=u_r$ for $1\leq r<k$, it belongs to $V_i$ exactly for $i\leq r$. Its probability of being absent after step $4$ is therefore
\[
\prod_{i=1}^{r}\left(1-\frac{1}{n-i+1}\right)
\left(1-\frac{k-r}{n-r}\right)=\frac{n-r}{n}\cdot\frac{n-k}{n-r}=\frac{n-k}{n}.
\]
Conditional on the tuple, the underlying inclusion indicators are mutually independent across the subsets and across labels, and each trial in step $4$ affects only its own label. The returned inclusion indicators are therefore independent with common probability $k/n$. Since this conditional joint law is the same for every tuple, it is also the unconditional joint law.

Collecting the $k$ distinct labels in step $1$ takes $\sum_{i=0}^{k-1}n/(n-i)$ oracle draws in expectation. In step $2$, \textsc{Sim-Duplicate-Subset} requests an expected $d(n-i+1)$ draws from $V_i$ in invocation $i$. Conditional on the history when a draw is requested, its rejection cost has mean $n/(n-i+1)$. Thus invocation $i$ costs $n\,d(n-i+1)/(n-i+1)$ oracle draws in expectation. Step $4$ makes one restricted draw from $V\setminus\{u_1,\ldots,u_i\}$ per trial and costs $\sum_{i=1}^{k-1}n/(n-i)$ oracle draws in expectation. Adding these costs gives the sum in \eqref{eq:improved-bink-draws}. Its upper bound follows from $d(s)<(e^2-1)/2$ for all $s\geq 1$. For fixed $k$, $n(H_n-H_{n-k})=k+\mathcal{O}(1/n)$, which yields the stated asymptotic bound.
\end{proof}

\section{Conclusion} \label{sec:conclusion}

For families with uniformly computable point masses, exact simulation from uniform draws on an unknown set and local fair bits is equivalent to computing an inverse-polynomial lower bound from each outcome and any size at which it has positive probability. The staged sampler establishes sufficiency for arbitrary countable supports.
We thus demonstrate that many distributions relying on the size of the unknown set are unsimulable.  
We also introduce novel efficient sampling techniques.
For fixed $k$, our construction samples a $k/n$ binomial subset using at most $(e^2+3)k/2-1+\mathcal{O}(1/n)$ oracle draws in expectation as $n$ grows. With an ideal peer oracle over a fixed set of existing peers, a joining peer can use those sampled identifiers to send replacement requests. Independent inclusion and uniformly chosen replacements preserve independent uniform partial views after the join.

An avenue for future research is to investigate the impact of biased samplers over an unknown set $V$ on the randomness guarantees of distributions that depend on $V$. Understanding how deviations from uniformity affect the simulated distributions—and whether algorithmic adjustments can compensate for these biases—remains an open and intriguing problem.  
Additionally, all our results apply to the number of non-faulty nodes when using an ideal Byzantine Fault-Tolerant (BFT) peer sampler—an unrealistic sampler that never selects a Byzantine node.  
An interesting direction for future research would also be to investigate the exact impact of randomness guarantees in more practical BFT peer samplers and to quantify the bias introduced in the simulation by Byzantine nodes.  

\section{Acknowledgments}

The vast majority of the results of this work are unpublished results from different parts of the author's PhD thesis~\cite{duvignau2015maintenance} from 2015, so well before our current AI era. We thank Philippe Duchon for reviewing and providing feedback on earlier versions of some of these results.

As per the current publication policies on AI disclosure, we hereby elaborate on our precise usage of ``Artificial Intelligence (AI) Tools'' in the development of this manuscript.
Automatic machinery has been used to translate the PhD LaTeX source from French to English, proof by proof, each being individually reviewed thereafter.
This translation process did not eliminate the need for major editing work to put the paper in its present form.
The paper's diagrams were produced through iterative interactions with a code development assistant.
As a personal project to increase the author's proficiency in Lean verification, a work in progress\footnote{\url{https://github.com/rduvignau/leanproofs/tree/main/unknown_simulation}.} aims to formalize the entire work in Lean 4. This task requires substantial effort to formalize the algorithmic parts and the combinatorial constructions.
As part of the pre-formalization work, an automated, machine-led scan discovered some minor inconsistencies in a few statements. It goes without saying that all such inconsistencies have been thoroughly fixed and properly reviewed.
Let us finally note that this manuscript is publicly available on arXiv, hence it can be ingested by whichever human or machine is interested in its content.

\newcommand{\etalchar}[1]{$^{#1}$}


\end{document}